\documentclass[a4paper,11pt]{article}

\pdfoutput=1 % Use pdflatex; figures can be PDF, PNG, or JPG.

\usepackage{jcappub}
\usepackage{booktabs}
\usepackage[T1]{fontenc}
\usepackage{graphicx}
\usepackage{comment}
\usepackage{xcolor}
\definecolor{notecolor}{rgb}{0.8,0,0}

\title{\boldmath Persistence of Warm Dark Matter Signatures in \(z=6\) Quasar Proximity Zones in a Photoheated Intergalactic Medium}

\author[a]{Akshat Tripathi,}
\author[b]{Soumak Maitra,}
\author[b]{Girish Kulkarni,}
\author[c]{Matteo Viel,}
\author[d]{Sindhu Satyavolu,}
\author[e]{and James S. Bolton}

\affiliation[a]{
    Indian Institute of Technology Kharagpur, Kharagpur 721302, India
}

\affiliation[b]{
    Tata Institute of Fundamental Research, Homi Bhabha Road, Mumbai 400005, India
}

\affiliation[c]{
    SISSA International School for Advanced Studies, Via Bonomea 265, 34136 Trieste, Italy
}

\affiliation[d]{
    Institut de F\'isica d'Altes Energies (IFAE), Edifici Cn, Campus UAB, 08193 Bellaterra (Barcelona), Spain
}

\affiliation[e]{
    School of Physics and Astronomy, University of Nottingham, University Park, Nottingham NG7 2RD, United Kingdom
}

\emailAdd{tripathiakshat1904@gmail.com}
\emailAdd{soumak.maitra@tifr.res.in}
\emailAdd{kulkarni@theory.tifr.res.in}
\emailAdd{viel@sissa.it}
\emailAdd{ssatyavolu@ifae.es}
\emailAdd{james.bolton@nottingham.ac.uk}

\abstract{
The Ly$\alpha$ forest provides some of the strongest
astrophysical constraints on warm dark matter (WDM),
whose free streaming suppresses small-scale structure.
Although higher redshifts may offer greater sensitivity
to this suppression, the intergalactic Ly$\alpha$ forest
becomes increasingly saturated at $z\gtrsim6$.
Quasar proximity zones, where intense ionizing radiation
allows measurable transmission, offer an alternative
probe at these epochs. We investigate the Ly$\alpha$ transmitted-flux power
spectrum of quasar proximity zones at $z=6$, using
cosmological simulations of cold dark matter (CDM)
and thermal-relic WDM with particle masses of
$2$, $3$, and $4\,\mathrm{keV}$, together with
time-dependent one-dimensional radiative transfer.
We measure the power spectrum of the direct transmitted
flux using an optimal quadratic estimator (OQE)
adapted to finite, non-periodic sightlines. We find a scale-dependent suppression of WDM flux
power relative to CDM that strengthens as the WDM
particle mass decreases. For the $3\,\mathrm{keV}$
model, the power is approximately $40\%$ lower than
CDM at intermediate wavenumbers for a quasar lifetime
of $1\,\mathrm{Myr}$. The suppression persists across
the quasar lifetimes considered and depends relatively
weakly on luminosity and host-halo selection. Importantly, this WDM mass dependence persists despite
prior IGM photoheating and subsequent quasar irradiation,
extending earlier studies of initially cold, neutral gas.
The signal nevertheless remains sensitive to the
pre-quasar ionization state.
 These results highlight the potential of high-redshift
quasar proximity zones as a complementary probe of
small-scale dark-matter structure and the importance
of astrophysical conditions in interpreting the signal.
}

\begin{document}

% Original manuscript begins here
\setcounter{page}{1}
\maketitle

% =============================================================================
% 1. INTRODUCTION
% =============================================================================

\section{Introduction}
\label{sec:introduction}

The $\Lambda$ cold dark matter ($\Lambda$CDM) model provides
a remarkably successful description of the large-scale
structure and evolution of the Universe \cite{Planck2018VI}.
Despite this success, the microscopic nature of dark matter
remains unknown. If dark matter consists of particles,
determining their mass and other microscopic properties
is one of the fundamental goals of modern cosmology and
particle physics. The distribution of matter on small
scales offers a means of constraining these properties
through their influence on cosmological structure formation.
In particular, dark matter particles with a non-negligible
primordial velocity dispersion can suppress the growth of
density perturbations below a characteristic free-streaming
scale, as in warm dark matter (WDM) models
\cite{Bode2001,Viel2005}. For thermal-relic WDM constituting
the dark matter abundance, lower particle masses correspond
to larger free-streaming scales and consequently stronger
suppression of small-scale matter fluctuations
\cite{Bode2001,Viel2005,Viel2013}. Measurements of the
distribution of matter on these scales therefore provide
a means of constraining the mass of thermal-relic dark
matter particles.

The Ly$\alpha$ forest observed in the spectra of distant
quasars is one of the most powerful probes of small-scale
cosmological structure \cite{McQuinn2016}. Absorption by
residual neutral hydrogen in the intergalactic medium (IGM)
encodes information about the density, temperature, and
velocity structure of the gas along the line of sight.
In particular, the one-dimensional transmitted-flux power
spectrum provides a statistical characterization of the
scale dependence of fluctuations in Ly$\alpha$ transmission
\cite{McDonald2006}. Measurements of the Ly$\alpha$ forest
flux power spectrum, interpreted using cosmological
hydrodynamical simulations, have consequently yielded some
of the most stringent astrophysical constraints on the
free-streaming properties of dark matter
\cite{Narayanan2000,Viel2005,Viel2013,Baur2016,Irsic2017,
PalanqueDelabrouille2020,Garzilli2021,Irsic2024}.
For example, Ir\v{s}i\v{c} et al.~\cite{Irsic2024} obtained
a lower limit of $m_{\rm WDM}>5.7\,\mathrm{keV}$ at 95 per
cent confidence for thermal-relic WDM, under their adopted
modelling assumptions. Extending such measurements to
higher redshifts is particularly attractive, as non-linear
gravitational evolution has had less time to regenerate
small-scale matter power, and the imprint of dark matter
free streaming on the Ly$\alpha$ flux power can consequently
be more pronounced \cite{Viel2013,Garzilli2019,Irsic2024}.

The interpretation of the Ly$\alpha$ forest power spectrum
in terms of dark matter microphysics is complicated by
the thermal and ionization history of the IGM. Thermal
Doppler broadening suppresses small-scale structure in the
absorption spectra and depends on the instantaneous
temperature of the absorbing gas. Gas pressure, on the
other hand, smooths the underlying baryon density field
in response to its past thermal evolution
\cite{GnedinHui1998,Kulkarni2015,Nasir2016,Garzilli2019}.
Both processes can therefore produce a suppression of
small-scale flux power that is partially degenerate with
that induced by dark matter free streaming
\cite{Viel2013,Irsic2017,Garzilli2019,Garzilli2021,
Puchwein2023,Irsic2024}. A further difficulty arises when
extending Ly$\alpha$ forest measurements to the epoch of
reionization. Owing to the large Ly$\alpha$ absorption
cross-section, even a small residual neutral-hydrogen
fraction can render the IGM highly opaque
\cite{GunnPeterson1965}. Observations show that the
effective Ly$\alpha$ optical depth increases rapidly
towards $z\simeq6$, with the transmitted flux becoming
increasingly saturated \cite{Fan2006,Bosman2022}.
Consequently, much of the information about the underlying
gas density fluctuations becomes inaccessible through
conventional Ly$\alpha$ forest measurements at these
redshifts. Accessing this information requires regions
in which the neutral-hydrogen abundance is sufficiently
reduced to permit measurable Ly$\alpha$ transmission.

The proximity zones of luminous high-redshift quasars
provide an opportunity to circumvent this observational
limitation. The enhanced ionizing radiation field in
the vicinity of a quasar reduces the neutral-hydrogen
fraction, allowing appreciable Ly$\alpha$ transmission
over distances of several proper Mpc even when the
surrounding Ly$\alpha$ forest is highly opaque
\cite{Fan2006,BoltonHaehnelt2007}. The sizes of these
transmission regions have been extensively investigated
as probes of quasar lifetimes and the ionization state
of the IGM, although their sensitivity to the latter
depends on the ionization conditions of the surrounding
gas \cite{BoltonHaehnelt2007,Lidz2007,Eilers2017,
Davies2020,ChenGnedin2021,Satyavolu2023}. However, the
detailed absorption structure within proximity zones
also carries information about the density and thermal
properties of the surrounding gas
\cite{Lidz2007,Bolton2010,Bolton2012}.
The potential to recover gas density fluctuations from
proximity-zone spectra has been demonstrated using
cosmological simulations \cite{ChenGnedinDensity2021}
and subsequently investigated using high-resolution
spectra of quasars at $z\simeq6$ \cite{Chen2022}.
The scale dependence of the transmitted-flux structure
within these regions therefore offers a complementary
means of probing small-scale cosmological structure
during the epoch of reionization.

The potential of high-redshift quasar proximity zones
as probes of small-scale dark matter structure was
demonstrated by Davies \& Hennawi
\cite{DaviesHennawi2023}. They exploited the fact that,
before hydrogen reionization, cold baryons can
closely trace the underlying dark matter distribution
down to very small scales. Although quasar irradiation
rapidly heats and ionizes the surrounding IGM, the
hydrodynamical response to this heating occurs on
considerably longer timescales. Proximity-zone spectra
can therefore retain information about the small-scale
structure of the initially cold gas. Using high-resolution
hydrodynamical simulations and one-dimensional radiative
transfer, Davies \& Hennawi showed that the transmitted-flux
power spectrum and flux probability distribution function
at $z=7.5$ are sensitive to dark matter free streaming
and pre-reionization X-ray heating.

An important question is whether this sensitivity to
dark matter free streaming persists in regions that
have already undergone hydrogen reionization. As noted
by \cite{DaviesHennawi2023}, the clustering of galaxies
around massive quasar-hosting haloes may cause the
surrounding IGM to be reionized well before the quasar
becomes active. The gas can consequently have sufficient
time to respond hydrodynamically to photoheating,
suppressing the small-scale baryonic structure that
makes proximity zones sensitive to dark matter free
streaming \cite{GnedinHui1998,Kulkarni2015,Nasir2016,
Puchwein2023}. While quasar irradiation can restore
measurable Ly$\alpha$ transmission in an otherwise opaque
IGM, it cannot recover density fluctuations already
erased by gas pressure. Establishing whether an
appreciable WDM signature survives under these
conditions is particularly relevant at $z\simeq6$,
where quasars are more abundant than at higher
redshifts \cite{Schindler2023,Matsuoka2023} and
high-quality spectroscopic observations are available
\cite{Chen2022,Dodorico2023}.

A further difference concerns the quasar environment.
To resolve the fine structure of the cold,
pre-reionization IGM, Davies \& Hennawi
\cite{DaviesHennawi2023} employed hydrodynamical
simulation boxes only $1\,h^{-1}\,\mathrm{cMpc}$
on a side and constructed longer sightlines by
concatenating randomly selected segments. Their
calculations therefore treated quasar environments
as representative of the average IGM rather than
explicitly sampling regions around massive haloes.
The overdense environments of quasar hosts can
influence the distribution of absorbing gas and
the propagation of ionizing radiation. It is
therefore useful to examine whether the imprint
of WDM on proximity-zone transmission depends
on the selected host-halo environment.

We use cosmological hydrodynamical simulations from
the {\sc Sherwood--Relics} suite \cite{Puchwein2023},
in which the gas evolves under a redshift-dependent
ultraviolet background \cite{Puchwein2019}, accounting
for the photoheating and subsequent hydrodynamical
evolution of the IGM. We consider CDM and thermal-relic
WDM models with particle masses of $2$, $3$, and
$4\,\mathrm{keV}$, chosen to span a range of small-scale
matter-power suppressions rather than to derive a new
lower limit on the WDM particle mass. 
The $40\,h^{-1}\,\mathrm{cMpc}$ simulation volumes allow
us to extract continuous, halo-centred sightlines
rather than constructing them from randomly selected
segments. We consider two deliberately separated
CDM-selected host-halo mass samples and use
coordinate-matched sightlines to compare the CDM
and WDM models. We then perform time-dependent
one-dimensional radiative-transfer calculations
to generate mock quasar proximity-zone spectra
\cite{BoltonHaehnelt2007,Satyavolu2023}. In addition
to the dependence on WDM particle mass, we examine
how the transmitted-flux power and its fractional
suppression depend on quasar lifetime, luminosity,
and host-halo selection.

We characterize the scale dependence of the resulting
Ly$\alpha$ transmission using an optimal quadratic
estimator \cite{Hamilton1997,TegmarkTaylorHeavens1997,
Karacayli2020}, adapted to the finite, non-periodic
sightlines considered here. Unlike conventional
Ly$\alpha$ forest power-spectrum measurements
\cite{McDonald2006,Karacayli2020}, our estimator is
applied directly to the transmitted flux without
subtracting or normalizing by the mean transmission,
thereby retaining information about both the radially
varying proximity-zone transmission profile and the
fluctuations around it.

We find that the characteristic mass-dependent
suppression of small-scale flux power in WDM remains
appreciable despite prior IGM photoheating and pressure
smoothing. For our fiducial quasar parameters, the
$3\,\mathrm{keV}$ WDM model exhibits approximately
$40$ per cent less flux power than CDM over a range of
intermediate and small scales. Although the absolute
transmitted-flux power depends on the quasar lifetime
and luminosity, the fractional WDM suppression exhibits
a comparatively weak dependence on these parameters
and persists across different CDM-selected halo
populations. The signal nevertheless remains sensitive
to the pre-quasar ionization state. We further
investigate the effects of finite spectral resolution,
pixelization, and observational noise, adopting
instrumental and noise characteristics motivated by
the XQR-30 quasar spectroscopic survey
\cite{Dodorico2023}. We find that the characteristic
WDM suppression remains discernible over a restricted
range of wavenumbers. These results motivate the use
of quasar proximity zones as a complementary probe
of small-scale dark matter structure in a previously
photoheated IGM.

The paper is organized as follows.
In section~\ref{sec:simulations}, we describe the
cosmological simulations and sightline construction.
Section~\ref{subsec:radiative_transfer} presents the
radiative-transfer calculations and the generation
of mock proximity-zone spectra.
In section~\ref{sec:power_estimator}, we describe
the flux power-spectrum estimator.
We investigate the dependence of the flux power on
dark matter and astrophysical parameters in
section~\ref{sec:cdm_wdm_results}.
Section~\ref{sec:photoionization_front_evolution}
examines the evolution of the quasar-induced
ionization response, while
section~\ref{sec:observational_effects} investigates
the impact of observational effects.
We discuss our results and conclude in
section~\ref{sec:discussion_conclusions}.

\section{Generating mock quasar sightlines}
\label{sec:simulations}

To construct mock quasar proximity-zone spectra, we use
cosmological hydrodynamical simulations to model the
distribution and physical state of the intergalactic medium
(IGM) at $z=6$. Dark matter haloes are identified as
potential quasar hosts, and sightlines are extracted through
the surrounding IGM. The gas density, temperature, peculiar
velocity, and ionization state along these sightlines provide
the initial conditions for subsequent one-dimensional
radiative-transfer calculations. We first describe the
underlying simulations and then outline the halo selection
and sightline extraction procedure.

\subsection{Hydrodynamical simulations and dark matter models}
\label{subsec:cosmological_simulations}

We use cosmological hydrodynamical simulations from the
{\sc Sherwood--Relics} suite \cite{Puchwein2023}, which
builds upon the original {\sc Sherwood} simulations
\cite{Bolton2017}. The simulations were performed using
modified versions of the parallel Tree-PM smoothed-particle
hydrodynamics (SPH) code {\sc P-GADGET-3}, an extension
of {\sc GADGET-2} \cite{Bolton2017,Springel2005}.
The {\sc Sherwood--Relics} simulations employ a
non-equilibrium thermochemistry solver to follow the
ionization and thermal evolution of the IGM
\cite{Puchwein2015,Puchwein2023}.

We consider four dark matter models: cold dark matter
(CDM) and thermal-relic warm dark matter (WDM) with
particle masses $m_{\rm WDM}=4$, $3$, and
$2\,\mathrm{keV}$ \cite{Puchwein2023,Irsic2024}.
Each simulation evolves $2048^3$ dark matter particles
and $2048^3$ gas particles in a periodic cubic volume
of side length $L_{\rm box}=40\,h^{-1}\,\mathrm{cMpc}$.
The dark matter and gas particle masses are
$M_{\rm dm}=5.37\times10^5\,h^{-1}\,M_\odot$ and
$M_{\rm gas}=9.97\times10^4\,h^{-1}\,M_\odot$,
respectively, and the comoving gravitational softening
length is $l_{\rm soft}=0.78\,h^{-1}\,\mathrm{ckpc}$
\cite{Puchwein2023}. All four simulations were initialized with
matched Fourier phases, allowing us to compare
corresponding large-scale structures across the
different dark matter models \cite{Bolton2017}.
The simulations adopt the cosmological parameters
$\Omega_{\rm m}=0.308$, $\Omega_\Lambda=0.692$,
$\Omega_{\rm b}=0.0482$, $h=0.678$,
$\sigma_8=0.829$, and $n_{\rm s}=0.961$,
together with a primordial helium mass fraction
$Y_{\rm p}=0.24$ \cite{Puchwein2023,Bolton2017}.
Throughout this work, we use the simulation snapshots
at $z=6$.

The simulations considered here employ a spatially
homogeneous ultraviolet background (UVB), with
photoionization and photoheating rates that evolve
with redshift. This treatment is based on the UVB
model of \cite{Puchwein2019}, with different
photoheating normalizations explored in the
{\sc Sherwood--Relics} suite \cite{Puchwein2023}.
Unlike the patchy-reionization simulations in the
same suite, these runs do not explicitly model
spatial variations in the ionizing radiation field.
The gas and ionization properties in the $z=6$
snapshots are used as the pre-quasar initial
conditions for the subsequent one-dimensional
radiative-transfer calculations.

The WDM initial conditions are obtained by
suppressing small-scale fluctuations in the
linear matter power spectrum relative to CDM
\cite{Bolton2017,Irsic2024}. This suppression
is quantified by the transfer function
\begin{equation}
    T_{\rm WDM}(k)
    \equiv
    \left[
        \frac{P^{\rm lin}_{\rm WDM}(k)}
             {P^{\rm lin}_{\rm CDM}(k)}
    \right]^{1/2},
    \label{eq:wdm_transfer_definition}
\end{equation}
where $P^{\rm lin}_{\rm WDM}(k)$ and
$P^{\rm lin}_{\rm CDM}(k)$ are the corresponding
linear matter power spectra. For thermal-relic WDM,
the transfer function is parametrized as
\cite{Viel2005,Viel2013,Irsic2024}
\begin{equation}
    T_{\rm WDM}(k)
    =
    \left[
        1+(\alpha k)^{2\mu}
    \right]^{-5/\mu},
    \qquad
    \mu=1.12,
    \label{eq:wdm_transfer_function}
\end{equation}
where $\alpha$ characterizes the scale of the
power suppression. For the adopted cosmology,
this scale is given by
\cite{Viel2005,Viel2013,Irsic2024}
\begin{equation}
    \alpha
    \simeq
    70\,\mathrm{ckpc}
    \left(
        \frac{m_{\rm WDM}}{1\,\mathrm{keV}}
    \right)^{-1.11}.
    \label{eq:wdm_alpha}
\end{equation}
Here, $k$ denotes the comoving spatial wavenumber
in $\mathrm{cMpc}^{-1}$. In the subsequent
transmitted-flux power-spectrum analysis, we use
velocity-space wavenumbers in
$\mathrm{s\,km^{-1}}$. For $k\ll\alpha^{-1}$,
$T_{\rm WDM}(k)\rightarrow 1$, and the linear
power spectra of WDM and CDM are nearly identical.
At larger wavenumbers, the WDM power is
increasingly suppressed, with lower WDM particle
masses corresponding to stronger suppression.

\begin{figure*}[t]
    \centering
    \includegraphics[width=\textwidth]
    {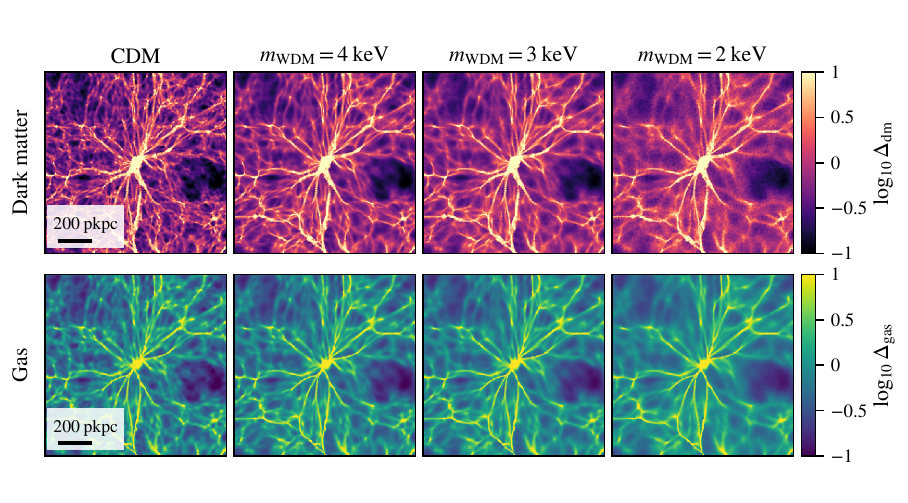}
\caption{
    Two-dimensional slices of the dark matter
    (upper row) and gas (lower row) density fields
    at $z=6$ for CDM and thermal-relic WDM
    models with $m_{\rm WDM}=4$, $3$, and
    $2\,\mathrm{keV}$ (left to right).
    Colours indicate
    $\log_{10}(\rho_i/\bar{\rho}_i)$,
    with a common colour scale of $[-1,1]$
    for each component.
    The scale bars correspond to
    $200\,\mathrm{pkpc}$.
}
    \label{fig:cdm_wdm_density_slices}
\end{figure*}

Figure~\ref{fig:cdm_wdm_density_slices} compares
the gas and dark matter density fields at $z=6$.
Large-scale structures remain broadly similar across the models, while the small-scale structures progressively get smoother towards lower WDM particle masses.

\subsection{Halo selection and sightlines}
\label{subsec:halo_selection_sightlines}

Halos in the $z=6$ snapshot were identified using the friends-of-friends (FoF) halo-finder  with a linking length $b=0.2$ times the mean interparticle spacing \cite{Conaboy2025,Springel2005}. The mass used throughout the analysis is the total FoF group mass,
$M_{\rm h}=M_{\rm h,dm}+M_{\rm h,gas}+M_{\rm h,\star}$, where
$M_{\rm h,dm}$, $M_{\rm h,gas}$, and $M_{\rm h,\star}$ are the dark matter,
gas, and stellar components, respectively
\cite{Conaboy2025}. We use the FoF group masses and catalogue positions for the sample selection described below.

We rank the CDM FoF groups by decreasing total
group mass and construct two samples containing
100 haloes each. The high-mass sample comprises
the 100 most massive haloes in the CDM volume,
spanning $M_{\rm h}\simeq1.88\times10^{11}$--%
$1.08\times10^{12}\,M_\odot$.
The low-mass sample comprises the 100 lowest-mass
haloes satisfying $M_{\rm h}\geq10^{10}\,M_\odot$. The low-mass sample is intended to provide a substantially different host environment rather than to represent the expected host population of luminous high-redshift quasars.
The two samples, thus, allow us to test the sensitivity
of the proximity-zone statistics to the choice
of CDM-selected host environment. 
Clustering measurements of quasars at $z\simeq3$--$4$
suggest host-halo masses of order $10^{12}\,M_\odot$
or larger \cite{Shen2007}, although the typical
host masses of luminous quasars at $z\simeq6$ remain
uncertain. Previous proximity-zone studies indicate
that Ly$\alpha$ near-zone sizes depend only weakly
on the assumed host-halo mass at the scales of
interest \cite{Soltinsky2023,Satyavolu2023}. Our two deliberately separated mass samples therefore provide an explicit test of any host-mass dependence in the signal considered here.

The halo selection is performed exclusively on the CDM halo catalogue. For each
selected CDM halo, its catalogue position defines the origin of both the CDM and corresponding WDM sightlines. The WDM sightlines are therefore not
re-centered on the coordinates of independently identified WDM halos. Although the two simulations have matched initial phases,
nonlinear evolution can shift the centres of corresponding halos. Using the CDM position in both cases keeps the sightline geometry fixed between the two cosmologies and avoids introducing an additional difference through independent re-centring on the WDM halo. 
We therefore refer to these as coordinate-matched
CDM--WDM sightline pairs. In
appendix~\ref{app:halo_position_choice}, we test
the sensitivity of our results to this choice
by comparing with an alternative in which the
$3\,\mathrm{keV}$ WDM sightlines are extracted
around independently selected WDM haloes.

For each selected halo, we extract a one-dimensional skewer along the $x$-axis.
Each sightline contains $N_{\rm pix}=2048$ pixels and spans one full
simulation box length, $L_{\rm los}=40\,h^{-1}\,\mathrm{cMpc}$. The
corresponding comoving pixel spacing is therefore
$\Delta x=19.53\,h^{-1}\,\mathrm{ckpc}\simeq28.8\,\mathrm{ckpc}$. Exploiting the periodicity of the simulation volume, we translate the coordinate system so that the selected halo lies at the centre of the first sightline pixel, and trace the sightline in the positive \(x\)-direction.
Periodic boundary conditions are preserved, such that the sightline wraps across the box boundary when required and spans one continuous box length.

Gas properties are interpolated from the three-dimensional particle distribution onto the one-dimensional sightline grid using the SPH smoothing kernel. The resulting sightlines contain the baryon overdensity \(\Delta_{\rm b}\), line-of-sight peculiar velocity \(v_{\rm pec,\parallel}\), gas temperature \(T\), and neutral hydrogen fraction \(x_{\rm HI}\), which are passed to the subsequent one-dimensional radiative-transfer calculation\cite{Soltinsky2023}.
The baryon overdensity is obtained by standard SPH mass deposition. The neutral fraction is mass-weighted, whereas the peculiar velocity and temperature are HI-mass-weighted.

% =============================================================================
% 3. ONE-DIMENSIONAL RADIATIVE TRANSFER AND MOCK PROXIMITY-ZONE SPECTRA
% =============================================================================

\section{One-dimensional radiative transfer and mock proximity-zone spectra}
\label{subsec:radiative_transfer}

We post-process each sightline described in
section~\ref{subsec:halo_selection_sightlines} using the one-dimensional radiative-transfer (1D-RT) scheme of ~\cite{Satyavolu2023}. The calculation evolves the
non-equilibrium ionization states of hydrogen and helium together with
the gas temperature in response to ionizing radiation from the quasar
and the metagalactic ionizing background. The baryon-density field is held fixed during the radiative-transfer calculation, while the line-of-sight peculiar velocity from the hydrodynamical sightline is carried forward unchanged and used when constructing the mock Ly\(\alpha\) spectrum. Consistent with the simulations, we adopt a primordial helium mass fraction \(Y_{\rm p}=0.24\), corresponding to \(n_{\rm He}=Y_{\rm p}n_{\rm H}/[4(1-Y_{\rm p})]\).

The ionization state is evolved by accounting for photoionization by
the quasar and background radiation, collisional ionization, and
radiative recombination. Following ~\cite{BoltonHaehnelt2007,Rosdahl2013}, the coupled rate
equations are
\begin{subequations}
\label{eq:ionization_network}
\begin{align}
\frac{{\rm d}n_{\rm HII}}{{\rm d}t}
&=
n_{\rm HI}
\left[
    \Gamma_{\rm HI}
    + \Gamma_{\rm HI}^{\rm bg}
    + n_e \beta_{\rm HI}(T)
\right]
-
n_e n_{\rm HII}\alpha_{\rm HII}(T),
\label{eq:ion_hii}
\\[4pt]
\frac{{\rm d}n_{\rm HeII}}{{\rm d}t}
&=
n_{\rm HeI}
\left[
    \Gamma_{\rm HeI}
    + \Gamma_{\rm HeI}^{\rm bg}
    + n_e \beta_{\rm HeI}(T)
\right]
+
n_e n_{\rm HeIII}\alpha_{\rm HeIII}(T)
\nonumber\\
&\quad
-
n_{\rm HeII}
\left[
    \Gamma_{\rm HeII}
    + \Gamma_{\rm HeII}^{\rm bg}
    + n_e \beta_{\rm HeII}(T)
\right]
-
n_e n_{\rm HeII}\alpha_{\rm HeII}(T),
\label{eq:ion_heii}
\\[4pt]
\frac{{\rm d}n_{\rm HeIII}}{{\rm d}t}
&=
n_{\rm HeII}
\left[
    \Gamma_{\rm HeII}
    + \Gamma_{\rm HeII}^{\rm bg}
    + n_e \beta_{\rm HeII}(T)
\right]
-
n_e n_{\rm HeIII}\alpha_{\rm HeIII}(T).
\label{eq:ion_heiii}
\end{align}
\end{subequations}
Here, \(\Gamma_i\) and \(\Gamma_i^{\rm bg}\) denote the quasar and background photoionization rates of species \(i\), respectively. The coefficients \(\beta_i(T)\) and \(\alpha_i(T)\) are the temperature-dependent collisional-ionization and radiative-recombination coefficients, respectively. The electron number density is \(n_e=n_{\rm HII}+n_{\rm HeII}+2n_{\rm HeIII}\). The remaining neutral species follow from particle conservation, \(n_{\rm HI}=n_{\rm H}-n_{\rm HII}\) and \(n_{\rm HeI}=n_{\rm He}-n_{\rm HeII}-n_{\rm HeIII}\).

The quasar photoionization rate of species
$i\in\{{\rm HI},{\rm HeI},{\rm HeII}\}$ in a radial shell of volume
${\rm d}V$ at distance $r$ from the source is evaluated using the
photon-conserving treatment of \cite{BoltonHaehnelt2007},
\begin{equation}
\Gamma_i(r)
=
\frac{1}{n_i(r)\,{\rm d}V(r)}
\int_{\nu_i}^{\infty}
\frac{L_\nu}{h_{\rm P}\nu}
\exp[-\tau_\nu(r)]
P_i(r,\nu)\,
{\rm d}\nu,
\label{eq:photoionization_rate}
\end{equation}
where ${L_\nu}$ is the quasar specific luminosity, $\nu_i$ is the corresponding ionization-threshold frequency and
$h_{\rm P}$ is the Planck constant. The optical depth accumulated before photons enter the shell is the sum of the H\,{\sc i},
He\,{\sc i}, and He\,{\sc ii} contributions,
\begin{equation}
\begin{aligned}
\tau_\nu(r)
&=
\tau_\nu^{\rm HI}(r)
+
\tau_\nu^{\rm HeI}(r)
+
\tau_\nu^{\rm HeII}(r),
\\
\tau_\nu^i(r)
&=
\sum_{r'<r}
\Delta\tau_\nu^i(r')
=
\sum_{r'<r}
n_i(r')\,\sigma_\nu^i\,\Delta r,
\end{aligned}
\label{eq:ionizing_optical_depth}
\end{equation}
Here, \(\sigma_\nu^i\) is the photoionization cross-section of species \(i\), \(\Delta r\) is the shell width, and the sum extends over all shells interior to \(r\).

For the current shell, we define
\begin{equation*}
\begin{aligned}
p_i &= 1-e^{-\Delta\tau_\nu^i},
&
q_i &= e^{-\Delta\tau_\nu^i},
\\
\Delta\tau_\nu^{\rm tot}
&=
\sum_i\Delta\tau_\nu^i,
&
D
&=
\sum_k p_k\prod_{\ell\neq k}q_\ell .
\end{aligned}
\end{equation*}
For the current shell, \(p_i=1-e^{-\Delta\tau_\nu^i}\) is the probability that a photon is absorbed by species \(i\), while \(q_i=e^{-\Delta\tau_\nu^i}\) is the corresponding transmission probability. The total probability for absorption by any species is \(1-e^{-\Delta\tau_\nu^{\rm tot}}\), while the normalization factor \(D\) distributes this absorption among the three species. The probability that a photon entering the
current shell is absorbed by species $i$ is
then given by
\begin{equation}
P_i
=
\frac{
    p_i\displaystyle\prod_{j\neq i}q_j
}{
    D
}
\left(
    1-\exp[-\Delta\tau_\nu^{\rm tot}]
\right).
\label{eq:absorption_probability}
\end{equation}
This construction distributes the photons absorbed in each shell among H\,{\sc i}, He\,{\sc i}, and He\,{\sc ii} while explicitly conserving the total number of absorbed photons \cite{Mellema2006}.

We model the quasar as a constant-luminosity
``lightbulb'' source over an active lifetime
$t_{\rm q}$. We adopt the retarded-time
description appropriate for radiative transfer
along the observer's line of sight
\cite{BoltonHaehnelt2007}. In this description,
$t_{\rm q}$ specifies the duration of quasar
illumination sampled by the observed absorption
spectrum. The radiative-transfer evolution at
different radii therefore does not correspond
to a simultaneous physical-time slice.

For the ionizing continuum, we adopt the
power-law spectrum used by Satyavolu et
al.~\cite{Satyavolu2023}, based on the quasar
spectral measurements of Lusso et
al.~\cite{Lusso2015},
\begin{equation}
L_\nu
=
L_{\rm HI}
\left(
    \frac{\nu}{\nu_{\rm HI}}
\right)^{-\alpha_{\rm ion}},
\qquad
\nu \geq \nu_{\rm HI},
\label{eq:quasar_spectrum}
\end{equation}
where $\nu_{\rm HI}=c/(912\,\text{\AA})$ is the H\,{\sc i}
ionization-threshold frequency. Following Lusso et
al.~\cite{Lusso2015}, we adopt a UV continuum slope
$L_\nu\propto\nu^{-0.61}$ between $1450\,\text{\AA}$ and the
H\,{\sc i} ionization edge. Defining
$\nu_{1450}=c/(1450\,\text{\AA})$, the normalization is specified by
the rest-frame UV absolute magnitude $M_{1450}$ through
\begin{equation*}
\begin{aligned}
L_{1450}
&=
10^{(51.60-M_{1450})/2.5}
\ {\rm erg\,s^{-1}\,Hz^{-1}},
\\
L_{\rm HI}
&=
L_{1450}
\left(
    \frac{\nu_{\rm HI}}{\nu_{1450}}
\right)^{-0.61}.
\end{aligned}
\end{equation*}
The corresponding hydrogen-ionizing photon-production rate is
\begin{equation*}
\dot{N}_{\gamma}
=
\int_{\nu_{\rm HI}}^{\infty}
\frac{L_\nu}{h_{\rm P}\nu}\,
{\rm d}\nu
=
\frac{L_{\rm HI}}
     {h_{\rm P}\alpha_{\rm ion}} .
\end{equation*}
Unless otherwise stated, we adopt $M_{1450}=-27.0$ and
$\alpha_{\rm ion}=1.7$, corresponding to a hydrogen-ionizing
photon-production rate
$\dot{N}_{\gamma}\simeq1.84\times10^{57}\ {\rm s^{-1}}$.
We consider quasar lifetimes
$t_{\rm q}=0.1,\ 0.5,\ 1,\ 5,$ and $10\,{\rm Myr}$.

Before the quasar turns on, the background photoionization rates
$\Gamma_i^{\rm bg}$ are reconstructed from the initial gas state by
requiring H\,{\sc i}, He\,{\sc i}, and He\,{\sc ii} in each sightline
cell to satisfy ionization equilibrium, following ~\cite{Satyavolu2023} and
\cite{ChenGnedin2021}. These reconstructed rates are used to
initialize the 1D-RT post-processing and should therefore be
distinguished from the spatially homogeneous UVB history used during
the hydrodynamical simulation.

The background photoheating rate is reconstructed
independently in each sightline cell from the
pre-quasar thermal and ionization state.
We impose an approximate balance between
background photoheating and atomic cooling
prior to quasar turn-on,
\begin{equation}
\label{eq:background_thermal_balance}
\begin{aligned}
\mathcal{H}_{\rm bg}(r,t_0)
&=
\Lambda_{\rm micro}(r,t_0),
\\
\Lambda_{\rm micro}
&=
\Lambda_{\rm rec}
+
\Lambda_{\rm ff}
+
\Lambda_{\rm exc}
+
\Lambda_{\rm ci},
\end{aligned}
\end{equation}
where $t_0$ denotes the initial pre-quasar state,
and the terms on the right-hand side correspond
to radiative-recombination, free--free,
collisional-excitation, and collisional-ionization
cooling, respectively.

Inverse-Compton cooling against the cosmic
microwave background and adiabatic cooling
associated with Hubble expansion are excluded
from this initialization balance, but are included
during the subsequent thermal evolution.
The reconstructed background photoheating rate
therefore corresponds to approximate local atomic
thermal balance rather than complete thermal
equilibrium including cosmological cooling.

The resulting volumetric background photoheating
rate is held fixed throughout the
radiative-transfer calculation,
\begin{equation}
    \mathcal{H}_{\rm bg}(r,t)
    =
    \mathcal{H}_{\rm bg}(r,t_0).
\end{equation}
In contrast, the cooling rates and quasar-induced
photoheating are evaluated using the evolving
temperature and ionization state of the gas.

We use the temperature-dependent collisional-ionization and Case-A
radiative recombination coefficients of Hui \& Gnedin
\cite{HuiGnedin1997}. Case-A recombination includes recombinations to
all bound levels, including direct recombinations to the ground state,
consistent with the adopted radiative-transfer prescription
\cite{Bolton2009,Davies2016}. We neglect secondary ionizations by
energetic photoelectrons. For the highly ionized pre-quasar IGM
considered here, their contribution is expected to be small because
the collisional-ionization energy-loss time of energetic
photoelectrons becomes long at low neutral fractions. Secondary ionizations can be important during
the propagation of ionization fronts through
substantially neutral gas \cite{Davies2016}.

The gas temperature is evolved simultaneously with the ionization
state following Satyavolu et al.~\cite{Satyavolu2023},
\begin{equation}
\frac{\mathrm{d}T}{\mathrm{d}t}
=
\frac{2}{3}
\frac{\mu m_{\rm H}}
     {\rho k_{\rm B}}
\left(
    \mathcal{H}-\Lambda
\right)
-
2H(z)T
-
\frac{T}{n}
\frac{\mathrm{d}n}{\mathrm{d}t},
\label{eq:temperature_evolution}
\end{equation}
where $\mu$ is the dimensionless mean molecular weight,
$m_{\rm H}$ is the hydrogen-atom mass, $\rho$ is the gas mass density,
$n$ is the total number density of thermal particles, and $k_{\rm B}$
is the Boltzmann constant. The quantities $\mathcal{H}$ and $\Lambda$
denote the total volumetric heating and cooling rates, respectively,
and $H(z)$ is the Hubble parameter.

The total photoheating rate in a shell at distance $r$ is decomposed
into contributions from the background and the quasar,
\begin{equation}
\begin{aligned}
\mathcal{H}(r)
&=
\mathcal{H}_{\rm bg}(r)
+
\mathcal{H}_{\rm QSO}(r),
\\[3pt]
\mathcal{H}_{\rm QSO}(r)
&=
\sum_{i\in\{\mathrm{HI},\,\mathrm{HeI},\,\mathrm{HeII}\}}
\frac{1}{\mathrm{d}V(r)}
\int_{\nu_i}^{\infty}
\left(
    h_{\rm P}\nu-h_{\rm P}\nu_i
\right)
\frac{L_\nu}{h_{\rm P}\nu}
\exp[-\tau_\nu(r)]
P_i(r,\nu)\,
\mathrm{d}\nu .
\end{aligned}
\label{eq:photoheating_rate}
\end{equation}
Here, $h_{\rm P}\nu-h_{\rm P}\nu_i$ is the excess energy of an
absorbed photon above the ionization threshold of species $i$.

During the subsequent evolution, $\Lambda$ includes
radiative-recombination and collisional-excitation cooling
\cite{HuiGnedin1997}, free--free emission and collisional-ionization
cooling \cite{Cen1992}, and inverse-Compton cooling against the cosmic
microwave background \cite{Peebles1971}. Adiabatic cooling associated
with cosmic expansion is written separately as the $-2H(z)T$ term in
equation~\eqref{eq:temperature_evolution}. The final term,
$-(T/n)\,\mathrm{d}n/\mathrm{d}t$, accounts for the temperature change
associated with variations in the total number of thermal particles
as the ionization state evolves. Thus, inverse-Compton cooling and
Hubble-expansion cooling are omitted only when reconstructing the
initial $\mathcal{H}_{\rm bg}$; both are included during the
subsequent thermal evolution.

The coupled thermochemistry equations are integrated on the same
uniform 2048-cell grid used to construct the sightlines. Following ~\cite{Davies2016}, the photoionization and photoheating
integrals are evaluated using 80 logarithmically spaced frequency bins
over the range
$\nu_{\rm HI}\leq\nu\leq40\nu_{\rm HI}$, corresponding to photon
energies of $13.6$--$544\,{\rm eV}$. We use the time-integration
scheme of ~\cite{Satyavolu2023}: the temperature
equation is advanced explicitly, while the hydrogen and helium
ionization equations are evolved using the semi-implicit formulation
of ~\cite{Rosdahl2013}. Evolution proceeds using a fixed
parent time step for the sightline; within each parent step, the
thermochemical evolution is sub-cycled as required by reducing the
time step whenever the fractional change in an evolved
thermochemical variable exceeds the adopted $10\%$ tolerance.

After evolving the thermochemistry to the desired quasar age, we
construct a mock Ly$\alpha$ transmission spectrum using the evolved
neutral-hydrogen density and temperature fields together with the
line-of-sight peculiar velocity inherited from the hydrodynamical
sightline. Following~\cite{Weinberger2018}, the
Ly$\alpha$ optical depth is evaluated assuming a Voigt absorption
profile, accounting for both the Hubble flow and the line-of-sight
peculiar velocity in the mapping between position and absorption
frequency. At spectral pixel $i$, the optical depth is obtained
by summing the contributions from all cells along the sightline,
\begin{equation}
\tau(i)
=
\frac{\nu_{\alpha}\sigma_{\alpha}}{\sqrt{\pi}}
\sum_{j=0}^{N_{\rm pix}-1}
\frac{n_{\rm HI}(j)\,\mathrm{d}R_j}
{\Delta\nu_{\rm D}(j)}
H\!\left[a(j),x(i,j)\right],
\label{eq:lya_optical_depth}
\end{equation}
where $\nu_\alpha$ and $\sigma_\alpha$ are the Ly$\alpha$
transition frequency and cross-section normalization,
respectively, $n_{\rm HI}(j)$ is the proper neutral-hydrogen
number density, and $\mathrm{d}R_j$ is the proper path length
of cell $j$. The function
$H(a,x)$ is the dimensionless Voigt--Hjerting function.

For a gas element in cell $j$, the Doppler width, damping parameter,
and dimensionless frequency displacement are
\begin{equation*}
\begin{aligned}
\Delta\nu_{\rm D}(j)
&=
\frac{\nu_\alpha}{c}
\sqrt{
    \frac{2k_{\rm B}T(j)}{m_{\rm H}}
},
\\[4pt]
a(j)
&=
\frac{
    \Lambda_\alpha
}{
    4\pi\Delta\nu_{\rm D}(j)
},
\\[4pt]
x(i,j)
&=
\sqrt{
    \frac{m_{\rm H}}
         {2k_{\rm B}T(j)}
}
\left[
    v_H(i)
    - v_H(j)
    - v_{\rm pec}(j)
\right].
\end{aligned}
\end{equation*}
Here, $\Lambda_\alpha$ is the H\,{\sc i} $2p\rightarrow1s$ decay
rate, $v_H$ is the Hubble-flow velocity, and $v_{\rm pec}$ is the
line-of-sight peculiar velocity. The normalized Voigt line profile is
related to $H(a,x)$ through
\begin{equation*}
\phi(\nu)
=
\frac{
    H(a,x)
}{
    \sqrt{\pi}\,\Delta\nu_{\rm D}
}.
\end{equation*}
We evaluate $H(a,x)$ using the analytic approximation of \cite{TepperGarcia2006}.

The transmitted Ly$\alpha$ flux is then $F=\exp(-\tau)$. For
measurements of the proximity-zone extent, we smooth the transmitted
flux with a $20\,\text{\AA}$ boxcar filter and denote the resulting
smoothed transmission by $F_{20}$. Following ~\cite{Fan2006}, the proximity-zone size $R_{\rm p}$ is defined as
the proper distance from the quasar to the first location at which
$F_{20}<0.1$. The $20\,\text{\AA}$ smoothing is used only when
determining $R_{\rm p}$; unless otherwise stated, the power-spectrum
analysis below is performed on the unsmoothed, native-resolution
transmitted-flux field $F$. We use the full 2048-pixel sightline
for each power-spectrum measurement, without truncating it at
$R_{\rm p}$ or applying another radial crop.

\begin{figure}[tbp]
    \centering
    \includegraphics[width=0.9\textwidth]{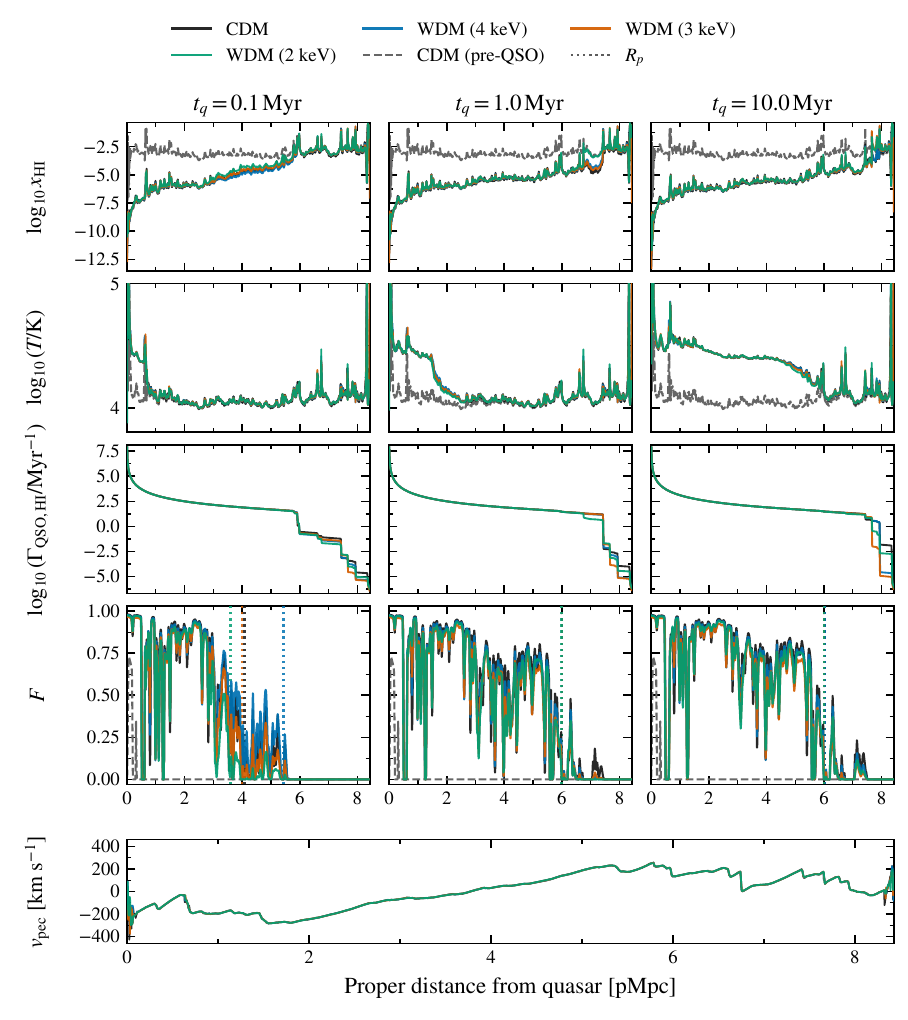}
    \caption{
        Evolution of a representative coordinate-matched sightline at $t_{\rm q}=0.1$, $1$, and $10\,\mathrm{Myr}$ (columns) for CDM and WDM models, as identified in the legend. From top to bottom: neutral-hydrogen fraction, gas temperature, HI photoionization rate, transmitted flux, and line-of-sight peculiar velocity. Black curves indicate the pre-quasar CDM reference where shown; vertical markers in the flux panels indicate the proximity-zone boundaries determined from the smoothed transmission.
    }
    \label{fig:fiducial_sightline_3_lifetimes}
\end{figure}

Figure~\ref{fig:fiducial_sightline_3_lifetimes} illustrates the complete
post-processing sequence for a representative matched CDM--WDM
sightline. The panels show the neutral-hydrogen distribution, temperature,
Ly$\alpha$ optical depth, transmitted flux, and line-of-sight peculiar
velocity for representative quasar ages $t_{\rm q}=0.1,\ 1,$ and
$10\,{\rm Myr}$, alongside the pre-quasar reference where shown.
This illustrates how the evolved thermochemical state maps into the
observable transmitted-flux field. This example is intended only to illustrate the construction of
the mock proximity-zone spectra; the statistical CDM--WDM comparison is
presented in the subsequent analysis.

% =============================================================================
% 4. ONE-DIMENSIONAL FLUX POWER-SPECTRUM ESTIMATION
% =============================================================================

\section{One-dimensional flux power-spectrum estimation}
\label{sec:power_estimator}

We characterize the scale-dependent differences between CDM and WDM
proximity-zone sightlines using the one-dimensional Ly$\alpha$
transmitted-flux power spectrum
\citep{McDonald2006,Viel2013,Irsic2017,Karacayli2020}.
Given the finite and non-periodic nature of proximity-zone spectra,
we adopt a pixel-space optimal quadratic estimator (OQE), which
provides a framework for treating finite sightlines and incorporating
noise and instrumental effects. The sensitivity of the recovered
flux power to the choice of estimator is examined separately in
appendix~\ref{app:estimator_comparison}, where we compare the OQE
with estimates obtained using a fast Fourier transform (FFT) and
a type-II discrete cosine transform (DCT-II).

\subsection{Optimal quadratic estimator}
\label{sec:oqe}

Our optimal quadratic estimator (OQE), or quadratic
maximum-likelihood estimator (QMLE), is based on
the Gaussian maximum-likelihood formalism
\citep{Hamilton1997,TegmarkTaylorHeavens1997,
TegmarkEtAl1998,Seljak1998} and its applications
to three-dimensional and one-dimensional
Ly$\alpha$ forest power-spectrum estimation
\citep{FontRibera2018,Karacayli2020}. The pixel-space formulation
accounts for finite-window mode coupling, noise and instrumental
effects through the covariance model without periodically identifying
the sightline endpoints. Fourier estimators can also incorporate
these effects \citep{Ravoux2023,Lokken2025}.

Conventional Ly$\alpha$ forest analyses estimate the power of the
normalized flux fluctuation,

\begin{equation}
\delta_F(v)
=
\frac{F(v)}{\langle F\rangle}-1.
\end{equation}

We instead apply the estimator directly to the transmitted flux,
$x_i\equiv F(v_i)$, along the full 2048-pixel simulated sightlines,
without radial cropping, mean subtraction, normalization or the
$20\,\text{\AA}$ smoothing used to define $R_{\rm p}$.
The resulting $P_F(k)$ characterizes the scale dependence of the
non-stationary flux field, retaining both the radial transmission
profile and fluctuations about it, unlike the conventional
homogeneous-forest power spectrum of $\delta_F$. We report
$kP_F(k)/\pi$.

In velocity coordinates, $\Delta v=H(z)\Delta R$, where $\Delta R$
is the proper pixel spacing. For a sightline of length
$L_v=N_{\rm pix}\Delta v$, the fundamental and Nyquist wavenumbers
are $k_{\rm fund}=2\pi/L_v$ and $k_{\rm Nyq}=\pi/\Delta v$,
respectively, in units of ${\rm s\,km^{-1}}$.

For a sightline data vector $\mathbf{x}$, we adopt the zero-mean
Gaussian working likelihood (up to an additive constant)

\begin{equation}
\ln\mathcal{L}
=
-\frac{1}{2}
\left[
    \ln\det\mathbf{C}
    +
    \mathbf{x}^{\rm T}\mathbf{C}^{-1}\mathbf{x}
\right],
\label{eq:oqe_likelihood}
\end{equation}

with covariance and band-power model

\begin{subequations}
\label{eq:oqe_covariance_model}
\begin{align}
\mathbf{C}
&=
\mathbf{S}
+
\mathbf{N},
\label{eq:oqe_total_covariance}
\\
P_F(k)
&=
P_{\rm fid}(k)
+
\sum_\alpha
\theta_\alpha w_\alpha(k),
\label{eq:oqe_band_model}
\\
\mathbf{S}
&=
\mathbf{S}_{\rm fid}
+
\sum_\alpha
\theta_\alpha\mathbf{Q}_\alpha,
\qquad
\mathbf{Q}_\alpha
\equiv
\frac{\partial\mathbf{C}}{\partial\theta_\alpha},
\label{eq:oqe_signal_covariance}
\end{align}
\end{subequations}

Here, $\mathbf{S}$ and $\mathbf{N}$ are the signal and noise
covariances, $P_{\rm fid}(k)$ is a continuous fiducial spectrum,
and $\theta_\alpha$ is the correction in the band defined by the
top-hat function $w_\alpha(k)$. We model the signal covariance as
translation invariant, depending only on $v_{ij}=v_i-v_j$.
This zero-mean working model is fitted to the uncentred second
moment of the flux and does not require the physical field to be
stationary or have zero mean. The covariance terms are

\begin{subequations}
\label{eq:oqe_pixel_covariance}
\begin{align}
S_{{\rm fid},ij}
&=
\int_0^{k_{\rm model}}
\frac{\mathrm{d}k}{\pi}\,
\cos(kv_{ij})\,
W^2(k)\,
P_{\rm fid}(k),
\label{eq:oqe_sfid}
\\
Q_{\alpha,ij}
&=
\int_{k_\alpha^-}^{k_\alpha^+}
\frac{\mathrm{d}k}{\pi}\,
\cos(kv_{ij})\,
W^2(k),
\label{eq:oqe_qmatrix}
\\
W(k)
&=
\exp\!\left(-\frac{k^2R^2}{2}\right)
\operatorname{sinc}
\!\left(
    \frac{k\Delta v_{\rm win}}{2}
\right),
\label{eq:oqe_window}
\end{align}
\end{subequations}

Here, $k_{\rm model}$ is the upper limit of the covariance model,
$k_\alpha^\pm$ are the band edges, $R$ is the Gaussian
spectral-resolution width, $\Delta v_{\rm win}$ is the effective
pixel-integration width, and $\operatorname{sinc}(x)=\sin(x)/x$
\citep{Karacayli2020}. For the idealized spectra in section~5,
$R=\Delta v_{\rm win}=0$ and hence $W(k)=1$, while the adopted
signal-to-noise ratio makes $\mathbf{N}\simeq0$. We account for
instrumental effects and observational noise in section~7.

Replacing the realization-dependent likelihood curvature by the Fisher
matrix gives the quadratic Newton update. Defining
$\mathbf{y}_s=\mathbf{C}_s^{-1}\mathbf{x}_s$ for sightline $s$, we
obtain

\begin{subequations}
\label{eq:oqe_update}
\begin{align}
g_\alpha
&=
\frac{1}{2}
\sum_s
\left[
    \mathbf{y}_s^{\rm T}
    \mathbf{Q}_\alpha
    \mathbf{y}_s
    -
    \operatorname{Tr}
    \left(
        \mathbf{C}_s^{-1}\mathbf{Q}_\alpha
    \right)
\right],
\label{eq:oqe_gradient}
\\
F_{\alpha\beta}
&=
\frac{1}{2}
\sum_s
\operatorname{Tr}
\left(
    \mathbf{C}_s^{-1}
    \mathbf{Q}_\alpha
    \mathbf{C}_s^{-1}
    \mathbf{Q}_\beta
\right),
\label{eq:oqe_fisher}
\\
\boldsymbol{\theta}_{\rm target}
&=
\boldsymbol{\theta}_{\rm cov}
+
\mathbf{F}^{-1}\mathbf{g},
\label{eq:oqe_newton_target}
\end{align}
\end{subequations}

Here, $\boldsymbol{\theta}_{\rm cov}$ denotes the correction used
to construct the current covariance. The inverse covariance sets
the statistical weighting; the fiducial spectrum provides a reference
for the corrections rather than fixing the recovered band powers.

We fit 20 science bands: three linearly spaced bands over
$k_{\rm fund}\leq k\leq5k_{\rm fund}$ and 17 logarithmically spaced
bands extending to $k_{\rm sci,max}=0.85k_{\rm Nyq}$. To account for
power outside this range, we marginalize over one low-$k$ nuisance
band ($0\leq k<k_{\rm fund}$) and three logarithmically spaced
high-$k$ guard bands extending from $k_{\rm sci,max}$ to
$k_{\rm model}=k_{\rm Nyq}$. The science cutoff excludes the scales
most susceptible to discretization and simulation-resolution effects.

We initialize $P_{\rm fid}(k)$ using an orthonormal type-II discrete
cosine transform (DCT-II) of the full sightlines. For DCT coefficient
$a_{s,m}$ of sightline $s$,

\begin{equation}
k_m
=
\frac{\pi m}{L_v^{\rm full}},
\qquad
P_{\rm DCT}(k_m)
=
\Delta v\,
\left\langle
a_{s,m}^2
\right\rangle_s ,
\label{eq:dct_fiducial}
\end{equation}

Here, $L_v^{\rm full}$ is the full sightline velocity length.
We discard the constant mode $m=0$ and interpolate the mean DCT
power in $(\ln k,\ln P)$. The DCT-II avoids periodic endpoint
identification (appendix~\ref{app:estimator_comparison}) and serves
only to initialize the covariance weighting.

Following \cite{Karacayli2020}, we smooth the spectrum used for
covariance weighting after the first Newton step by fitting a cubic
B-spline $f(\ln k)$ to $P_\alpha=P_{\rm fid}(k_\alpha)+\theta_\alpha$,
minimizing

\begin{equation}
\sum_\alpha
\omega_\alpha^2
\left[
    \ln P_\alpha
    -
    f(\ln k_\alpha)
\right]^2
+
\lambda
\int
\left[
    \frac{\mathrm{d}^2f}
         {\mathrm{d}(\ln k)^2}
\right]^2
\mathrm{d}\ln k ,
\label{eq:oqe_inner_spline}
\end{equation}

with $\lambda=0.1$ and inverse-uncertainty weights $\omega_\alpha\propto
P_\alpha/\sigma_{P,\alpha}$ fixed from the first Fisher covariance
of each solve. We use a fixed spline basis, excluding bands at the
positivity boundary from the spline fit but not from the OQE.
The smoothed spectrum sets the covariance weighting without
replacing the fitted band powers. Newton steps are under-relaxed by a factor of $1/2$,
with $\theta_\alpha\geq-0.999\min_{k\in\alpha}P_{\rm fid}(k)$
to maintain positive power. The inner solve terminates when the
root-mean-square band-power change across all fitted bands is below
$0.01$ in units of their marginal Fisher standard deviations,
or after 50 iterations.

Between inner solves, we update $P_{\rm fid}(k)$ by smoothly fitting
the science bands away from the positivity boundary. The smoothed
targets and proposed fiducial are restricted to within factors of
two and three of the raw OQE powers and previous fiducial,
respectively. We assess macro-iteration convergence using

\begin{equation}
\Delta\chi_F
=
\left[
\frac{
    \Delta\mathbf{P}^{\rm T}
    \mathbf{\Sigma}^{-1}
    \Delta\mathbf{P}
}{
    N_{\rm conv}
}
\right]^{1/2},
\label{eq:oqe_macro_convergence}
\end{equation}

where $\Delta\mathbf{P}$ is the change between successive OQE solutions,
$\mathbf{\Sigma}$ is the current marginalized Fisher covariance,
and $N_{\rm conv}=20$ is the number of science bands. We require
$\Delta\chi_F<0.01$, allowing at most 15 macro-iterations.
The stationary Gaussian and non-stationary proximity-zone-like
validation tests in appendix~C show close recovery of their respective
population targets over most of the reported range, with the largest
deviations at low $k$ for the latter test.

After convergence, we recompute the Fisher matrix at the final
covariance weighting and obtain the marginalized Gaussian science covariance $\mathbf{\Sigma}_{\rm sci}^{F}=
[\mathbf{F}_{\rm fit}^{-1}]_{\rm sci,sci}$ by inverting the full
24-parameter Fisher matrix before extracting the science block.
To account for sightline-to-sightline fluctuations
beyond the Gaussian Fisher approximation, we
estimate uncertainties using a whole-sightline
bootstrap, following the spectrum-level resampling
approach of \cite{Karacayli2020}.

We draw $B=5000$ bootstrap samples of complete sightlines with
replacement (random seed 12345). At fixed final covariance weighting,
we store each sightline's Fisher contribution $\mathbf{F}_s$ and
quadratic contribution
$q_{s,\alpha}=d_{s,\alpha}-b_{s,\alpha}-t_{s,\alpha}$, where
$d_{s,\alpha}=\mathbf{y}_s^{\rm T}\mathbf{Q}_\alpha\mathbf{y}_s$,
$b_{s,\alpha}=\operatorname{Tr}(\mathbf{C}_s^{-1}\mathbf{Q}_\alpha
\mathbf{C}_s^{-1}\mathbf{N}_s)$, and
$t_{s,\alpha}=\operatorname{Tr}(\mathbf{C}_s^{-1}\mathbf{Q}_\alpha
\mathbf{C}_s^{-1}\mathbf{S}_{\rm fid})$.
This allows the bootstrap band powers to be computed without further
pixel-level covariance inversions:

\begin{subequations}
\label{eq:oqe_bootstrap}
\begin{align}
\mathbf{F}^{(b)}
&=
\sum_{s\in b}
\mathbf{F}_s,
\qquad
\mathbf{q}^{(b)}
=
\sum_{s\in b}
\mathbf{q}_s,
\label{eq:oqe_bootstrap_sum}
\\
\boldsymbol{\theta}^{(b)}
&=
\frac{1}{2}
\left[
    \mathbf{F}^{(b)}
\right]^{-1}
\mathbf{q}^{(b)},
\label{eq:oqe_bootstrap_theta}
\\
\mathbf{P}^{(b)}
&=
\mathbf{P}_{\rm fid}
+
\boldsymbol{\theta}^{(b)}.
\label{eq:oqe_bootstrap_power}
\end{align}
\end{subequations}

where $\mathbf{P}_{\rm fid}$ is evaluated at the band centres.
For the science bands, the bootstrap covariance and $1\sigma$
uncertainties are

\begin{equation}
\mathbf{\Sigma}_{\rm boot}
=
\frac{1}{B-1}
\sum_{b=1}^{B}
\left(
    \mathbf{P}^{(b)}
    -
    \overline{\mathbf{P}}
\right)
\left(
    \mathbf{P}^{(b)}
    -
    \overline{\mathbf{P}}
\right)^{\rm T},
\qquad
\sigma_{\alpha,{\rm boot}}
=
\sqrt{
    \left(
        \mathbf{\Sigma}_{\rm boot}
    \right)_{\alpha\alpha}
},
\label{eq:oqe_bootstrap_covariance}
\end{equation}

where $\overline{\mathbf{P}}=B^{-1}\sum_b\mathbf{P}^{(b)}$.
The central band powers are measured from the full sightline sample.
For coordinate-matched CDM and WDM simulations, we preserve their
correlations by resampling the same sightline indices and estimating
ratio uncertainties from the distribution of
$\mathcal{R}_\alpha^{(b)}=
P_{{\rm WDM},\alpha}^{(b)}/P_{{\rm CDM},\alpha}^{(b)}$.

% =============================================================================
% 5. DARK-MATTER AND ASTROPHYSICAL DEPENDENCE
% =============================================================================

\section{Dark-matter signatures in the proximity-zone flux power}
\label{sec:cdm_wdm_results}

\begin{figure}[tbp]
    \centering
    \includegraphics[width=0.9\textwidth]
    {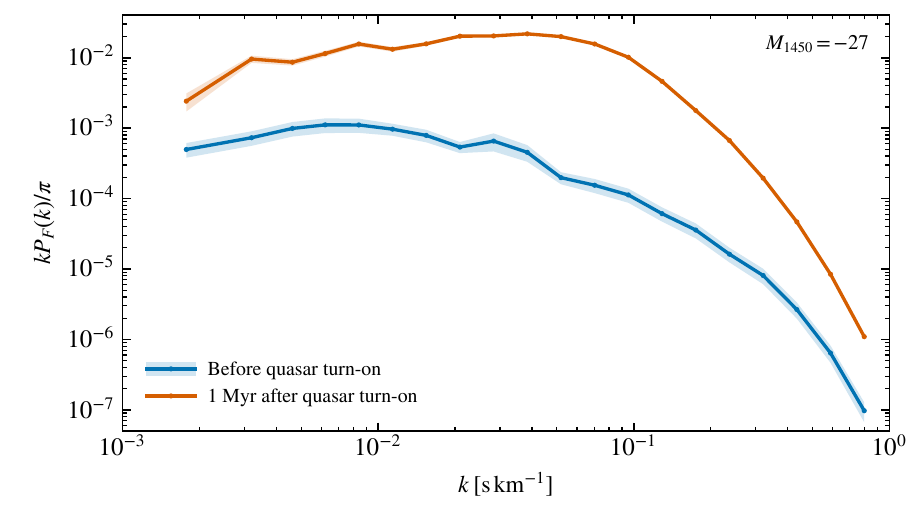}
    \caption{
        One-dimensional Ly$\alpha$ transmitted-flux power
        spectrum in the CDM model before quasar turn-on
        (blue) and after $1\,\mathrm{Myr}$ of irradiation
        (orange), for $M_{1450}=-27$. Shaded regions denote
        the $1\sigma$ bootstrap uncertainties.
    }
    \label{fig:pre_post_rt_power}
\end{figure}

We investigate the imprint of WDM on the one-dimensional Ly$\alpha$
transmitted-flux power spectrum in quasar proximity zones and its sensitivity
to quasar properties and host environment. Throughout this section, we use the
full, unsmoothed sightlines without imposing a radial cut based on the
proximity-zone size.
Figure~\ref{fig:pre_post_rt_power} compares the CDM flux power before quasar
turn-on and after $1\,\mathrm{Myr}$ of irradiation by a quasar with
$M_{1450}=-27$. Quasar photoionization reduces the neutral-hydrogen fraction,
allowing transmission fluctuations to emerge in regions that would otherwise
exhibit saturated Ly$\alpha$ absorption. The flux power increases by more than
an order of magnitude over much of the intermediate-wavenumber range,
illustrating the potential of proximity zones to probe small-scale structure
in the high-redshift IGM.

As discussed in section~\ref{sec:oqe}, the power measured directly from the
transmitted flux is sensitive to both the radial transmission profile and
fluctuations arising from the underlying IGM structure. It therefore depends
on the evolution of the quasar radiation field \cite{Satyavolu2023} as well as
on the density, temperature, ionization state, and peculiar velocity fields of
the IGM. The suppression of matter fluctuations by WDM free streaming need not
translate directly into an equivalent suppression of the flux power
\cite{Viel2013,Irsic2017,Irsic2024}.
To characterize the scale dependence of the WDM signature,
we define the ratio
\begin{equation}
    \mathcal{R}(k) \equiv
    \frac{P_F^{\rm WDM}(k)}
         {P_F^{\rm CDM}(k)},
    \label{eq:wdm_cdm_power_ratio}
\end{equation}
where the two power spectra are evaluated for identical
quasar parameters and sightline coordinates. Deviations
from unity quantify the fractional change in the flux
power relative to CDM.
Since the CDM and WDM simulations share the same initial phases and the
sightlines are matched in position and orientation, we estimate the
uncertainties in $\mathcal{R}(k)$ using paired whole-sightline bootstrap
realizations, retaining the covariance between the two power estimates
(section~\ref{sec:oqe}).

\subsection{Dependence on WDM particle mass}
\label{sec:wdm_mass_dependence}

We first consider the dependence of the flux power on the thermal-relic WDM
particle mass, adopting a fiducial quasar lifetime of $t_{\rm
q}=1\,\mathrm{Myr}$ and luminosity corresponding to $M_{1450}=-27$. We use
coordinate-matched sightlines originating from the 100 most massive CDM haloes
(section~\ref{subsec:halo_selection_sightlines}), with identical
radiative-transfer and power-spectrum estimation procedures for all
dark-matter models.

\begin{figure}[tbp]
    \centering
    \includegraphics[width=\textwidth]
    {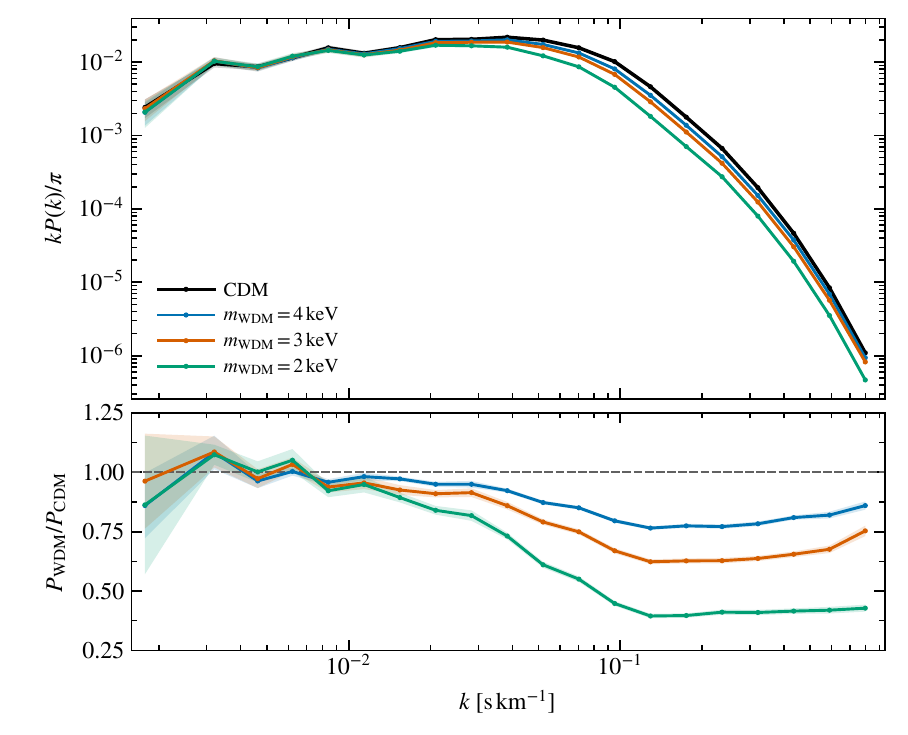}
    \caption{
        Dependence of the Ly$\alpha$ transmitted-flux
        power spectrum on WDM particle mass for
        $t_{\rm q}=1\,\mathrm{Myr}$ and $M_{1450}=-27$.
        Upper panel: dimensionless flux power,
        $kP_F(k)/\pi$, for CDM (black dashed) and WDM
        models with $m_{\rm WDM}=4$, $3$, and
        $2\,\mathrm{keV}$ (blue, orange, and green,
        respectively). Lower panel: the corresponding
        WDM-to-CDM power ratios. The sightlines originate
        from the fiducial sample of 100 CDM-selected
        haloes. Shaded regions and error bars in the
        upper panel denote the Fisher and bootstrap
        uncertainties, respectively. Shading in the
        lower panel represents the uncertainties in
        the power ratios.
    }
    \label{fig:fiducial_oqe_models_comparison_1Myr_M27}
\end{figure}

The upper panel of figure~\ref{fig:fiducial_oqe_models_comparison_1Myr_M27}
shows the dimensionless flux power, $kP_F(k)/\pi$, for CDM and WDM models with
particle masses of $4$, $3$, and $2\,\mathrm{keV}$. All four spectra exhibit a
broad maximum at $k\simeq0.02$--$0.03\,\mathrm{s\,km^{-1}}$, followed by a
rapid decline towards higher wavenumbers. The models yield comparable power on
large scales but increasingly differ towards smaller scales.
The lower panel of figure~\ref{fig:fiducial_oqe_models_comparison_1Myr_M27}
shows that the power ratios fluctuate about unity at
$k\lesssim10^{-2}\,\mathrm{s\,km^{-1}}$, with relatively large uncertainties
in the lowest-wavenumber bands. A systematic separation between the models
develops at $k\gtrsim3\times10^{-2}\,\mathrm{s\,km^{-1}}$. Over the interval
$k\simeq0.1$--$0.3\,\mathrm{s\,km^{-1}}$, the ratios reach approximately
$0.8$, $0.6$, and $0.4$ for $m_{\rm WDM}=4$, $3$, and $2\,\mathrm{keV}$,
respectively, corresponding to a suppression of $20$, $40$, and $60$ per cent
relative to CDM.
Following a progressive decrease in $\mathcal{R}(k)$ at intermediate
wavenumbers, the suppression becomes comparatively flat over this interval.
The WDM signature thus involves a scale-dependent modification of the flux
power rather than a simple change in its overall normalization.

The ordering with WDM particle mass is consistent with the larger
free-streaming lengths of lighter thermal relics and the consequent
suppression of small-scale density fluctuations. Notably, this ordering
persists in gas that has already undergone photoheating and pressure
smoothing, and has subsequently been irradiated by the quasar. Since the flux
power also depends on the ionization response of the gas, we next examine the
sensitivity of the suppression to quasar properties and host environment.

\subsection{Dependence on quasar properties}
\label{sec:quasar_properties_dependence}

The ionization structure of the IGM around a quasar depends on both the
duration and intensity of irradiation. We examine how variations in quasar
lifetime and luminosity affect the fractional WDM suppression for the $m_{\rm
WDM}=3\,\mathrm{keV}$ model, retaining the fiducial sample of CDM-selected
haloes.

\subsubsection{Quasar lifetime}
\label{sec:fiducial_wdm_signature}

\begin{figure}[tbp]
    \centering
    \includegraphics[width=\textwidth]
    {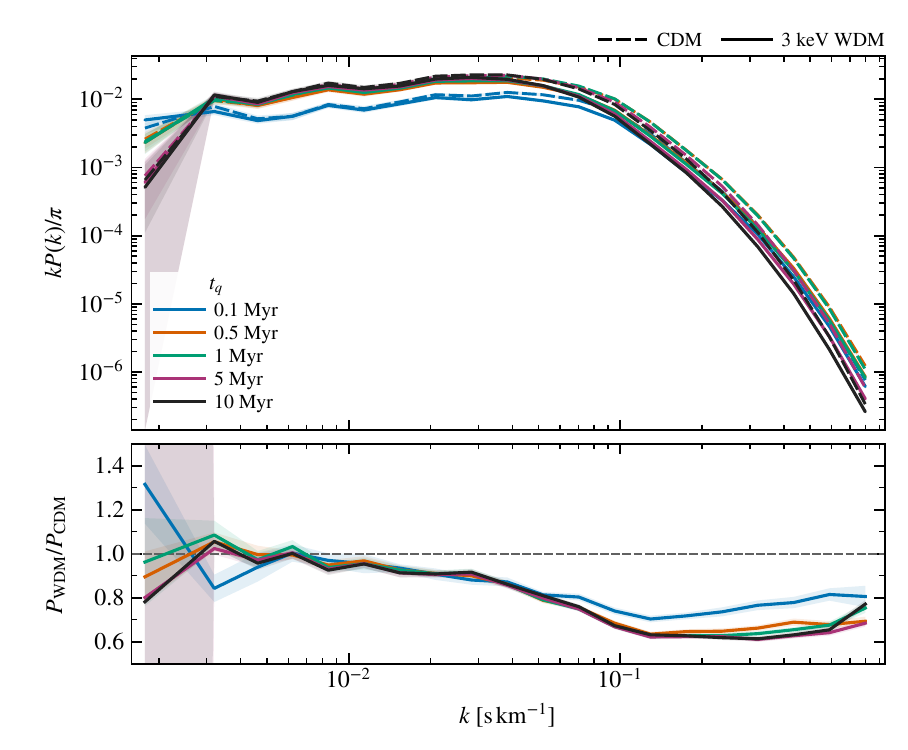}
    \caption{
        Dependence of the Ly$\alpha$ transmitted-flux
        power spectrum on quasar lifetime for CDM and
        $3\,\mathrm{keV}$ WDM at $M_{1450}=-27$.
        Upper panel: $kP_F(k)/\pi$ for
        $t_{\rm q}=0.1$, $0.5$, $1$, $5$, and
        $10\,\mathrm{Myr}$ (different colours).
        Dashed and solid curves correspond to CDM
        and WDM, respectively. Lower panel: the
        corresponding WDM-to-CDM power ratios.
        The sightlines originate from the fiducial
        CDM halo sample. Uncertainties are represented
        as in
        figure~\ref{fig:fiducial_oqe_models_comparison_1Myr_M27}.
    }
    \label{fig:fiducial_oqe_comparison}
\end{figure}

Figure~\ref{fig:fiducial_oqe_comparison} compares the
CDM and $m_{\rm WDM}=3\,\mathrm{keV}$ flux power spectra
for quasar lifetimes of $t_{\rm q}=0.1$, $0.5$, $1$,
$5$, and $10\,\mathrm{Myr}$, at fixed luminosity
$M_{1450}=-27$.

At $t_{\rm q}=0.1\,\mathrm{Myr}$, both the CDM and WDM spectra have lower
power over much of the intermediate-wavenumber range than at later times. The
most pronounced increase occurs between $t_{\rm q}=0.1$ and
$0.5\,\mathrm{Myr}$, with comparatively little evolution between $t_{\rm
q}=0.5$ and $10\,\mathrm{Myr}$. This behaviour reflects the evolution of the
ionization state and the associated transmission profile under sustained
quasar irradiation.

The fractional WDM suppression exhibits a weaker dependence on quasar
lifetime. As shown in the lower panel of
figure~\ref{fig:fiducial_oqe_comparison}, the power ratios for all five
lifetimes follow a similar scale dependence, fluctuating about unity at
$k\lesssim10^{-2}\,\mathrm{s\,km^{-1}}$, with the largest uncertainties in the
lowest-wavenumber bands.
A systematic suppression emerges at
$k\gtrsim(2$--$3)\times10^{-2}\,\mathrm{s\,km^{-1}}$, with
$\mathcal{R}(k)\simeq0.6$--$0.7$ at $k\simeq0.1$--$0.3\,\mathrm{s\,km^{-1}}$.
This corresponds to a suppression of approximately $30$--$40$ per cent, which
is somewhat weaker for the youngest quasar. The ratios exhibit a modest upturn
towards the highest wavenumbers while remaining below unity. Interpreting this
feature, where the absolute power is several orders of magnitude below its
maximum, requires further tests of numerical and estimator convergence.
The persistence of the suppression over two orders of magnitude in quasar
lifetime indicates that much of the lifetime dependence of the absolute power
cancels in the ratio. This does not imply that the ionization response is
independent of the dark-matter model, as we discuss in
section~\ref{sec:photoionization_front_evolution}.

\subsubsection{Quasar luminosity}
\label{sec:quasar_luminosity_dependence}

We consider quasars with rest-frame UV absolute magnitudes of $M_{1450}=-27$,
$-25$, and $-23$, spanning approximately a factor of 40 in monochromatic
luminosity at $1450\,\text{\AA}$. We retain the fiducial lifetime of $t_{\rm
q}=1\,\mathrm{Myr}$ and compare CDM with the $m_{\rm WDM}=3\,\mathrm{keV}$
model using the same coordinate-matched sightlines.

\begin{figure}[tbp]
    \centering
    \includegraphics[width=\textwidth]
    {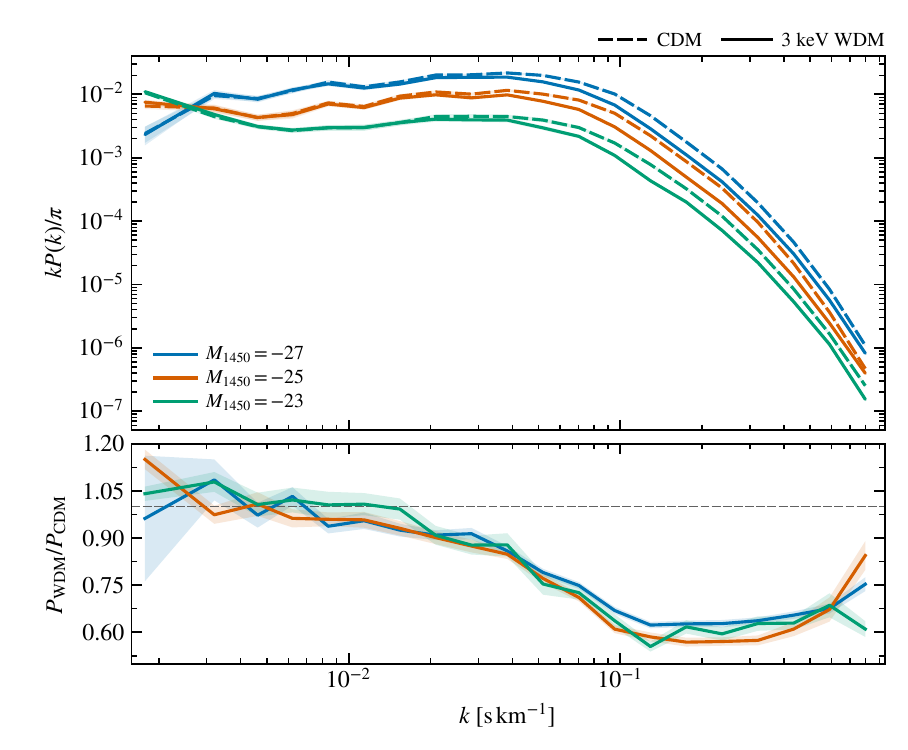}
    \caption{
        Dependence of the Ly$\alpha$ transmitted-flux
        power spectrum on quasar luminosity for CDM
        and $3\,\mathrm{keV}$ WDM at
        $t_{\rm q}=1\,\mathrm{Myr}$.
        Upper panel: $kP_F(k)/\pi$ for
        $M_{1450}=-27$, $-25$, and $-23$
        (blue, orange, and green, respectively).
        Dashed and solid curves correspond to CDM
        and WDM, respectively.
        Lower panel: the corresponding WDM-to-CDM
        power ratios. Uncertainties are estimated
        as in
        figure~\ref{fig:fiducial_oqe_models_comparison_1Myr_M27}.
    }
    \label{fig:luminosity_oqe_comparison}
\end{figure}

Figure~\ref{fig:luminosity_oqe_comparison} shows a strong dependence of the
absolute flux power on quasar luminosity. More luminous quasars yield greater
power at intermediate and high wavenumbers, consistent with the enhanced
transmission due to the higher photoionization rate. The peak flux power
differs by a factor of approximately five between the brightest and faintest
quasars.
The luminosity dependence is not, however, a purely multiplicative rescaling
of the power spectrum. Changes in luminosity affect both the transmission
fluctuations and the extent and shape of the radial transmission profile. This
is particularly relevant on large scales, where spectra at different
luminosities approach or cross one another.

Despite these differences in absolute power, the WDM-to-CDM ratios are similar
across the luminosity range considered. As in the lifetime comparison, the
ratios remain close to unity at low wavenumbers and decline systematically at
$k\gtrsim3\times10^{-2}\,\mathrm{s\,km^{-1}}$. Over
$k\simeq0.1$--$0.3\,\mathrm{s\,km^{-1}}$, the ratios lie within the
approximate range $\mathcal{R}(k)\simeq0.55$--$0.65$, corresponding to a
suppression of $35$--$45$ per cent relative to CDM.
Differences between luminosities become more apparent towards the highest
wavenumbers, where the ratios for the brighter quasars exhibit a modest
upturn. The lowest-wavenumber bands are characterized by relatively large
uncertainties.
Together, the lifetime and luminosity comparisons suggest that changes in the
quasar radiation field affect the CDM and WDM flux power in a broadly similar
manner. This result is restricted to the $m_{\rm WDM}=3\,\mathrm{keV}$ model
and the parameter ranges considered here.

\subsection{Dependence on host-halo mass}
\label{sec:halo_mass_dependence}

The flux power may also depend on the density, thermal, and velocity structure
of the IGM surrounding the quasar host halo. To assess the sensitivity of the
WDM signature to the host environment, we consider the two CDM-selected halo
samples described in section~\ref{subsec:halo_selection_sightlines}.
The high-mass sample comprises the 100 most massive CDM haloes, spanning
$M_{\rm h}\simeq1.88\times10^{11}$--$1.08\times10^{12}\,M_\odot$, while the
low-mass sample contains 100 CDM haloes with $M_{\rm
h}\simeq(1.00$--$1.01)\times10^{10}\,M_\odot$. Since the WDM sightlines
originate at the corresponding CDM halo coordinates, the comparison probes the
dependence on the CDM-selected host environment rather than on independently
selected haloes of equivalent mass in each cosmology.
We compare CDM with all three WDM models ($m_{\rm WDM}=4$, $3$, and
$2\,\mathrm{keV}$) for both samples, fixing $t_{\rm q}=1\,\mathrm{Myr}$ and
$M_{1450}=-27$. The sightline extraction, radiative-transfer and
power-spectrum estimation procedures are otherwise unchanged.

\begin{figure}[tbp]
    \centering
    \includegraphics[width=\textwidth]
    {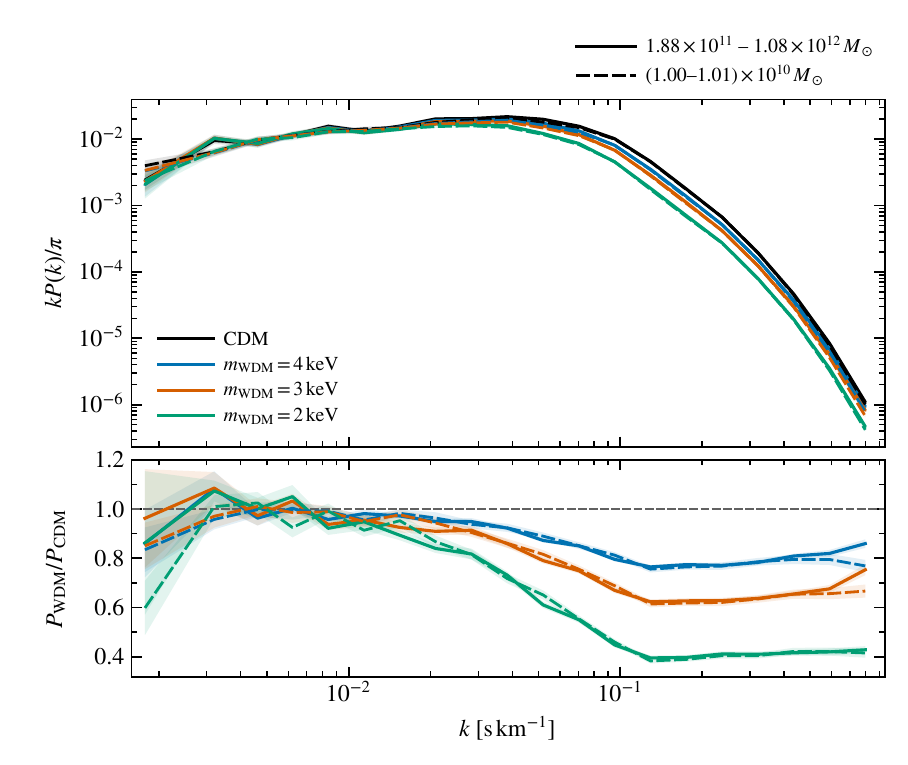}
    \caption{
        Dependence of the Ly$\alpha$ transmitted-flux
        power spectrum on the CDM-selected host-halo
        population at $t_{\rm q}=1\,\mathrm{Myr}$
        and $M_{1450}=-27$.
        Upper panel: $kP_F(k)/\pi$ for CDM (black)
        and WDM models with $m_{\rm WDM}=4$, $3$,
        and $2\,\mathrm{keV}$ (blue, orange, and
        green, respectively).
        Solid and dashed curves denote the
        high- and low-mass halo samples, spanning
        $M_{\rm h}\simeq1.88\times10^{11}$--$1.08
        \times10^{12}\,M_\odot$ and
        $M_{\rm h}\simeq(1.00$--$1.01)\times10^{10}
        \,M_\odot$, respectively.
        Each sample comprises 100 CDM-selected haloes.
        Lower panel: WDM-to-CDM power ratios evaluated
        separately for each halo population.
        Uncertainties are represented as in
        figure~\ref{fig:fiducial_oqe_models_comparison_1Myr_M27}.
    }
    \label{fig:lowmass_oqe_comparison}
\end{figure}

Despite the substantial difference in halo masses, the two populations yield
similar spectral shapes and relatively modest differences in absolute flux
power (figure~\ref{fig:lowmass_oqe_comparison}). In particular, the low-mass
sample exhibits slightly greater power over portions of the intermediate- and
high-wavenumber range.
The mass-dependent ordering of the WDM flux power
relative to CDM is preserved in both halo samples.
At $k\simeq0.1$--$0.3\,\mathrm{s\,km^{-1}}$,
the WDM-to-CDM ratios remain approximately $0.8$,
$0.6$, and $0.4$ for $m_{\rm WDM}=4$, $3$, and
$2\,\mathrm{keV}$, respectively. The differences
between halo populations are therefore smaller
than those arising from variations in the WDM
particle mass over this wavenumber interval.

Differences in $\mathcal{R}(k)$ between the halo samples are more apparent on
large scales, particularly in the lowest-wavenumber bands, where the
uncertainties are relatively large. At higher wavenumbers, the differences are
modest, although more evident for the $4\,\mathrm{keV}$ model than for the
$2\,\mathrm{keV}$ model.
The fractional WDM suppression is therefore comparatively insensitive to the
choice of CDM-selected host environment for the adopted quasar parameters.
Appendix~A presents a complementary test of the sightline origins for the
$3\,\mathrm{keV}$ model using independently selected WDM haloes. These results
do not establish halo-mass independence at other quasar lifetimes or
luminosities.

\subsection{Implications for the WDM signature}
\label{sec:wdm_signature_implications}

The results presented above demonstrate that the mass-dependent suppression of
small-scale proximity-zone flux power persists in a previously photoheated and
pressure-smoothed IGM at $z=6$.
Over the parameter ranges explored, the fractional suppression is less
sensitive to variations in quasar properties than the absolute flux power, and
its characteristic ordering with WDM particle mass is preserved across the two
CDM-selected halo populations.
The comparatively weak dependence of the power ratios on quasar properties
suggests that their effects on the absolute power partially cancel in
$\mathcal{R}(k)$. We examine the evolution of the quasar-induced ionization
response in section~\ref{sec:photoionization_front_evolution}.

We emphasize, however, that the relative insensitivity of $\mathcal{R}(k)$ to
the astrophysical parameters considered here does not necessarily imply an
absence of degeneracies with WDM particle mass in observational inference. The
directly measurable quantity is the transmitted-flux power itself, rather than
its ratio to a corresponding CDM realization. Quantifying these degeneracies
requires modelling the joint effects of the parameters on the flux power and
accounting for the covariance between wavenumber bands.
Within the adopted thermal and ionization history, the persistence of the WDM
suppression motivates the use of quasar proximity zones as a complementary
probe of small-scale matter fluctuations at redshifts where the conventional
Ly$\alpha$ forest is predominantly saturated.

% =============================================================================
% 6. EVOLUTION OF THE QUASAR PHOTOIONIZATION FRONT
% =============================================================================

\section{Propagation of the quasar-induced ionization response}
\label{sec:photoionization_front_evolution}

The results of section~\ref{sec:cdm_wdm_results} demonstrate
that the suppression of small-scale structure in WDM
leaves an appreciable imprint on the proximity-zone
flux power. In addition to modifying the underlying
gas distribution, dark matter free streaming may also
influence the attenuation of ionizing radiation from
the quasar by intervening absorbers. Previous work has shown that reduced small-scale
clumping in WDM can increase the mean free path of
hydrogen-ionizing photons at $z=6$, although pressure
smoothing and opacity from neutral islands can weaken
the contrast with CDM \cite{Cain2023MFP}. To investigate a related local
effect, we examine the spatial and temporal evolution
of the ionization structure along a representative
coordinate-matched CDM and WDM sightline.

Since the IGM at $z=6$ is already substantially ionized
prior to quasar turn-on, we characterize the propagation
of the quasar-induced ionization response in terms of
the fractional reduction in the local neutral-hydrogen
fraction, rather than adopting an absolute threshold
in $x_{\rm HI}$. For each dark-matter model, we define
\begin{equation}
    \Delta_{\rm ion}(r,t)
    \equiv
    \log_{10}\!\left[
        \frac{x_{\rm HI}(r,0)}{x_{\rm HI}(r,t)}
    \right],
    \label{eq:front_ionization_response}
\end{equation}
where $x_{\rm HI}(r,0)$ denotes the neutral-hydrogen
fraction at a proper distance $r$ from the quasar
prior to its turn-on.

We identify regions affected by quasar irradiation
using the criterion $\Delta_{\rm ion}\geq1.25$,
corresponding to a reduction in $x_{\rm HI}$ by a
factor of approximately 18 relative to its initial
value. To mitigate the contribution of isolated
threshold crossings, we require this criterion to
be satisfied over at least three consecutive radial
pixels, corresponding to approximately
$12\,\mathrm{pkpc}$ on our 2048-pixel grid at $z=6$.
The radial extent of the ionization response,
$R_{\rm ion}(t)$, is defined as the outermost boundary
of the regions satisfying these criteria. The
corresponding first-arrival time at a given radius
$r$ is then defined as
\begin{equation}
    t_{\rm arr}(r) \equiv
    \inf\left\{t:R_{\rm ion}(t)\geq r\right\}.
    \label{eq:ionization_front_arrival_time}
\end{equation}
We emphasize that $R_{\rm ion}$ is an operational
measure of the radial extent of quasar-induced
photoionization, distinct from the observationally
defined proximity-zone size $R_{\rm p}$, which is
determined from the smoothed Ly$\alpha$
transmitted-flux profile
(see section~\ref{subsec:radiative_transfer}).
The arrival times are expressed in the line-of-sight
retarded-time coordinate and characterize the
apparent evolution of the ionization response
sampled by quasar absorption spectra, rather than
the physical propagation time of an ionization
front on a simultaneous spatial slice.

\begin{figure}[tbp]
    \centering
    \includegraphics[width=\textwidth]
    {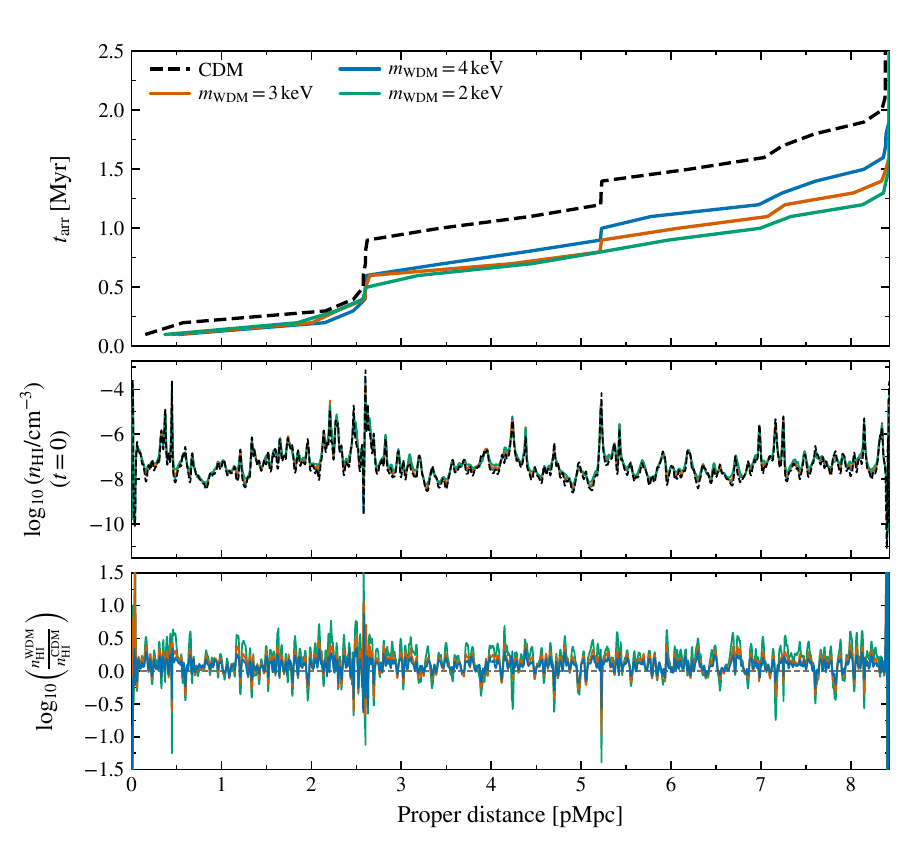}
    \caption{
        Propagation of the quasar-induced ionization
        response along a representative coordinate-matched
        sightline in CDM (blue) and WDM models with
        $m_{\rm WDM}=4$, $3$, and $2\,\mathrm{keV}$
        (green, orange, and red, respectively).
        Upper panel: first-arrival time, $t_{\rm arr}$,
        as a function of proper distance from the
        quasar, with the ionization-response front
        defined by $\Delta_{\rm ion}\geq1.25$ over
        at least three consecutive radial pixels.
        Lower panel: corresponding neutral-hydrogen
        number-density profiles. The shaded regions
        in the upper panel are intended to guide
        the eye and do not represent statistical
        uncertainties.
    }
    \label{fig:ionization_front_evolution}
\end{figure}

Figure~\ref{fig:ionization_front_evolution} presents
the evolution of the ionization response along the
representative sightline in the four dark-matter
models. While the radial extent of the response
evolves similarly during the early stages of quasar
irradiation, appreciable differences emerge beyond
$r\simeq2.5\,\mathrm{pMpc}$. Along this sightline,
the ionization response reaches larger radii at
earlier quasar ages in WDM than in CDM, exhibiting
a systematic ordering with WDM particle mass.
The $2\,\mathrm{keV}$ model exhibits the earliest
arrival times at large radii, followed by the
$3$ and $4\,\mathrm{keV}$ models. Beyond the prominent
absorption feature at $r\simeq5.2\,\mathrm{pMpc}$,
the arrival time in CDM is approximately
$1.4$--$1.5\,\mathrm{Myr}$, compared to
$0.9$--$1.1\,\mathrm{Myr}$ in the WDM models.
The radial arrival-time profiles also exhibit
abrupt changes, particularly in CDM, near
$r\simeq2.6$ and $5.2\,\mathrm{pMpc}$. These
locations coincide with prominent features in the
neutral-hydrogen number-density profiles, suggesting
that the differences in the ionization response
may be associated with the distribution of
intervening absorbing gas.

A possible explanation for this behaviour is the
differential attenuation of quasar ionizing radiation
along the sightline. The neutral-hydrogen number
density is given by $n_{\rm HI}=x_{\rm HI}n_{\rm H}$,
and its contribution to the ionizing optical depth
is determined by the integrated neutral-hydrogen
column density,
\begin{equation}
    \tau_\nu^{\rm HI}(r) =
    \int_0^r n_{\rm HI}(r')\,
    \sigma_\nu^{\rm HI}\,\mathrm{d}r',
\end{equation}
as described in equation~\eqref{eq:ionizing_optical_depth}.
Differences in the spatial distribution of neutral
hydrogen between CDM and WDM can therefore modify
the ionizing radiation field incident on gas at
larger radii. In particular, if the suppression of
small-scale structure in WDM reduces the opacity of
intervening absorbers, the gas beyond these systems
can experience a higher quasar photoionization rate,
potentially allowing it to reach the adopted
ionization-response threshold at earlier quasar ages.
The spatial association between the neutral-hydrogen
density features and the abrupt changes in the
arrival-time profiles is consistent with this
interpretation. However, since the measured response
also depends on the initial ionization state and
the subsequent thermochemical evolution of the gas,
a quantitative attribution of these differences
to H\,{\sc i} opacity alone would require further
investigation.

This comparison illustrates that differences in the
underlying dark-matter distribution may influence
proximity-zone transmission not only through their
effect on the gas-density field, but also through
the radiative response of the gas to quasar
irradiation. In this context, the comparatively weak
dependence of the ensemble-averaged WDM-to-CDM
power ratios on quasar lifetime, found in
section~\ref{sec:cdm_wdm_results}, does not necessarily
imply similar ionization histories in the two
cosmologies. Since
figure~\ref{fig:ionization_front_evolution}
illustrates the evolution along a single sightline,
establishing whether the mass-dependent ordering
of the ionization response is representative of
the full sightline ensemble, and quantifying its
contribution to the observed flux-power suppression,
would require further statistical analysis.

% =============================================================================
% 7. OBSERVATIONAL EFFECTS
% =============================================================================

\section{Impact of spectral resolution and observational noise}
\label{sec:observational_effects}

The analysis presented in section~\ref{sec:cdm_wdm_results}
was based on idealized transmitted-flux spectra. Here we examine
whether the mass-dependent suppression of the WDM flux power
persists in the presence of finite spectral resolution and
observational noise, which limit the sensitivity to small-scale
structure in observed quasar spectra.

We generate XQR-30-like mock-observed spectra by
applying instrumental broadening, spectral
pixelization, and observational noise to the
transmitted-flux fields obtained from our
radiative-transfer calculations. The XQR-30
survey provides high-resolution spectra of
quasars at $z\simeq6$, with a median
signal-to-noise ratio of approximately 29 per
$10\,\mathrm{km\,s^{-1}}$ pixel, measured near
rest-frame $1285\,\text{\AA}$
\cite{Dodorico2023}.

Motivated by these observational characteristics,
we convolve the transmitted-flux spectra with
a Gaussian line-spread function (LSF) of
full width at half maximum
$\mathrm{FWHM}=30\,\mathrm{km\,s^{-1}}$.
The resulting spectra are rebinned onto pixels
of width
$\Delta v_{\rm pix}\simeq10\,\mathrm{km\,s^{-1}}$
using flux-conserving averaging, yielding
approximately 593 pixels per sightline.
We subsequently add independent Gaussian
noise with a constant standard deviation
of $\sigma_F=1/30\simeq0.0333$ per pixel,
corresponding to a continuum signal-to-noise
ratio of $\mathrm{SNR}=30$.

This simplified observational model reproduces
representative resolution, pixelization, and
noise characteristics of the XQR-30 survey,
but does not incorporate the wavelength-dependent
noise and instrumental resolution of individual
observed spectra.

The flux power spectra are estimated using the
quadratic estimator described in
section~\ref{sec:oqe}, and we consider both the
dimensionless power, $kP_F(k)/\pi$, and the
WDM-to-CDM power ratio $\mathcal{R}(k)$ defined
in equation~\eqref{eq:wdm_cdm_power_ratio}.

The finite spectral resolution introduces a characteristic
smoothing scale in velocity space. For a Gaussian LSF
with standard deviation
\begin{equation}
    \sigma_{\rm LSF}
    = \frac{\mathrm{FWHM}}{2\sqrt{2\ln 2}}
    \simeq 12.7\,\mathrm{km\,s^{-1}},
\end{equation}
the combined effect of instrumental broadening and
spectral pixelization on the intrinsic flux power
can be approximately described by the window function
\begin{equation}
    W^2(k) =
    \exp\left(-k^2\sigma_{\rm LSF}^2\right)
    \left[
        \frac{\sin(k\Delta v_{\rm pix}/2)}
             {k\Delta v_{\rm pix}/2}
    \right]^2,
    \label{eq:instrumental_window}
\end{equation}
neglecting aliasing and finite-sightline effects.
Before any correction for the instrumental response
and noise, the expectation value of the measured
power spectrum is approximately
\begin{equation}
    P_F^{\rm obs}(k)
    = W^2(k)P_F(k) + P_N(k),
    \label{eq:observed_flux_power}
\end{equation}
where $P_N(k)$ denotes the noise power spectrum.

For the adopted instrumental configuration, the intrinsic flux
power is attenuated by more than a factor of five at
$k=0.1\,\mathrm{s\,km^{-1}}$, with substantially stronger
attenuation towards higher wavenumbers. Recovery of the intrinsic
power on these scales therefore becomes increasingly sensitive
to the noise contribution and the treatment of the instrumental
window function.

The mock-observed measurements use 30 coordinate-matched
sightlines per dark-matter model and halo selection, rather than
the 100 used in section~\ref{sec:cdm_wdm_results}. Differences
between the two sets of measurements therefore reflect both
observational processing and the reduced sightline sample.
Given this difference and the limitations of the adopted Gaussian
noise model, we restrict our interpretation to the qualitative
dependence of the recovered flux power on dark-matter and
astrophysical parameters over the range where the power estimates
remain stable.

To quantify the separation between the recovered CDM and WDM flux
power spectra relative to their statistical uncertainties, we define
the covariance-weighted separation
\begin{equation}
    D_{\rm sep} \equiv
    \left[
        \mathbf{d}^{\rm T}
        \boldsymbol{\Sigma}_{d}^{-1}
        \mathbf{d}
    \right]^{1/2},
    \qquad
    d_\alpha \equiv
    P_{F,\alpha}^{\rm CDM}
    -
    P_{F,\alpha}^{\rm WDM},
    \label{eq:covariance_weighted_separation}
\end{equation}
where $\mathbf{d}$ is the vector of band-power differences between
the two dark matter models for a given set of quasar parameters and
host-halo selection. The covariance matrix of this difference is
estimated from the paired whole-sightline bootstrap realizations
described in section~4.1 as
\begin{equation}
    \boldsymbol{\Sigma}_{d}
    =
    \frac{1}{B-1}
    \sum_{b=1}^{B}
    \left(
        \mathbf{d}^{(b)}-\overline{\mathbf{d}}
    \right)
    \left(
        \mathbf{d}^{(b)}-\overline{\mathbf{d}}
    \right)^{\rm T},
    \label{eq:separation_covariance}
\end{equation}
where $\mathbf{d}^{(b)}$ is the band-power difference in bootstrap
realization $b$ and
$\overline{\mathbf{d}}=B^{-1}\sum_{b=1}^{B}\mathbf{d}^{(b)}$.
The use of paired bootstrap realizations accounts for both
correlations between wavenumber bands and the cross-covariance
between the coordinate-matched CDM and WDM measurements.

We evaluate $D_{\rm sep}$ using the nine science bands lying
entirely within
$0.01 \leq k \leq 0.1\,{\rm s\,km^{-1}}$.
The same band selection is adopted for all comparisons to ensure
that the statistic characterizes the separation over a common
range of scales. Larger values of $D_{\rm sep}$ correspond to
greater separation between the two power spectra relative to
the estimated uncertainties. The statistic characterizes the
distinguishability of the models for the adopted mock sightline
samples and is not interpreted as a formal observational
detection significance.

\subsection{Dependence on WDM particle mass}
\label{subsec:noise_resolution_wdm_mass}

Following section~\ref{sec:wdm_mass_dependence}, we compare CDM
with thermal-relic WDM models of particle masses
$m_{\rm WDM}=4$, $3$, and $2\,\mathrm{keV}$, adopting the fiducial
quasar parameters $t_{\rm q}=1\,\mathrm{Myr}$ and $M_{1450}=-27$.
The 30 coordinate-matched sightlines are drawn from the fiducial
high-mass CDM halo sample.

\begin{figure}[tbp]
    \centering
    \includegraphics[width=\textwidth]
    {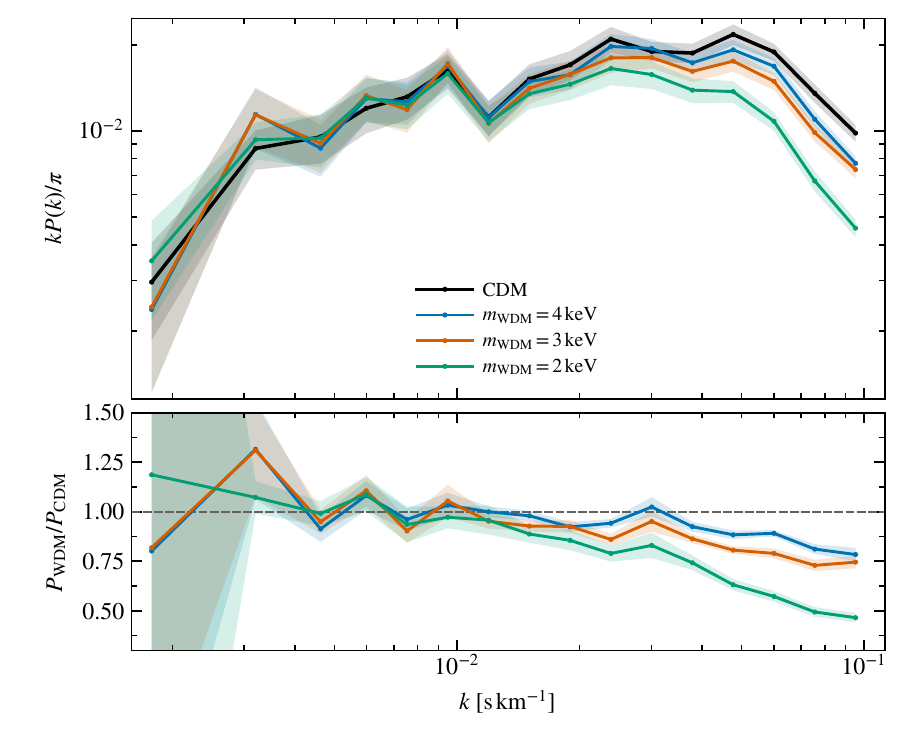}
    \caption{
        Dependence of the mock-observed Ly$\alpha$
        transmitted-flux power spectrum on WDM particle
        mass for $t_{\rm q}=1\,\mathrm{Myr}$ and
        $M_{1450}=-27$.
        Upper panel: dimensionless flux power,
        $kP_F(k)/\pi$, for CDM (black dashed) and WDM
        models with $m_{\rm WDM}=4$, $3$, and
        $2\,\mathrm{keV}$ (blue, orange, and green
        solid curves, respectively).
        Lower panel: the corresponding WDM-to-CDM
        power ratios, with the horizontal dashed
        line denoting unity.
       Each model comprises 30 coordinate-matched
sightlines drawn from the fiducial high-mass
halo sample, processed using an XQR-30-like
instrumental configuration with
$\mathrm{FWHM}=30\,\mathrm{km\,s^{-1}}$,
$\Delta v_{\rm pix}=10\,\mathrm{km\,s^{-1}}$,
and Gaussian noise with $\mathrm{SNR}=30$.
 }
    \label{fig:noisy_wdm_mass_comparison}
\end{figure}

As shown in the upper panel of
figure~\ref{fig:noisy_wdm_mass_comparison}, the recovered power
spectra remain closely grouped on large scales and retain the
broad maximum at $k\simeq0.02$--$0.04\,\mathrm{s\,km^{-1}}$
seen in the idealized measurements, followed by a decrease
towards higher wavenumbers. The corresponding power ratios
fluctuate about unity at $k\lesssim10^{-2}\,\mathrm{s\,km^{-1}}$,
while a systematic suppression emerges at
$k\simeq0.02$--$0.08\,\mathrm{s\,km^{-1}}$, generally strengthening
towards lower WDM particle masses. For the $2\,\mathrm{keV}$ model,
$\mathcal{R}(k)$ reaches approximately $0.45$--$0.6$ at
$k\simeq0.06$--$0.08\,\mathrm{s\,km^{-1}}$. The ratios for the
$3$ and $4\,\mathrm{keV}$ models remain closer to unity, with a
less pronounced separation than in the idealized comparison of
figure~\ref{fig:fiducial_oqe_models_comparison_1Myr_M27}.

At $k\gtrsim0.1\,\mathrm{s\,km^{-1}}$, the recovered power spectra
and their ratios exhibit abrupt variations and substantially larger
uncertainties, coinciding with the strong attenuation of the
intrinsic flux fluctuations by the instrumental window. The ratios
are particularly sensitive to uncertainties in the recovered CDM
power as it approaches zero. We therefore do not interpret these
high-wavenumber features as signatures of the underlying dark-matter
distribution in this or the subsequent comparisons.

\subsection{Dependence on quasar properties}
\label{subsec:noise_resolution_quasar_properties}

In section~\ref{sec:quasar_properties_dependence},
we found that variations in quasar lifetime and
luminosity substantially modify the absolute
transmitted-flux power, while having a comparatively
weak effect on the fractional suppression in WDM.
We now examine whether this behaviour is preserved
in the mock-observed spectra, restricting the
comparison to the $m_{\rm WDM}=3\,\mathrm{keV}$
model and the fiducial high-mass halo sample.

\subsubsection{Quasar lifetime}
\label{subsec:noise_resolution_lifetimes}

\begin{figure}[tbp]
    \centering
    \includegraphics[width=\textwidth]
    {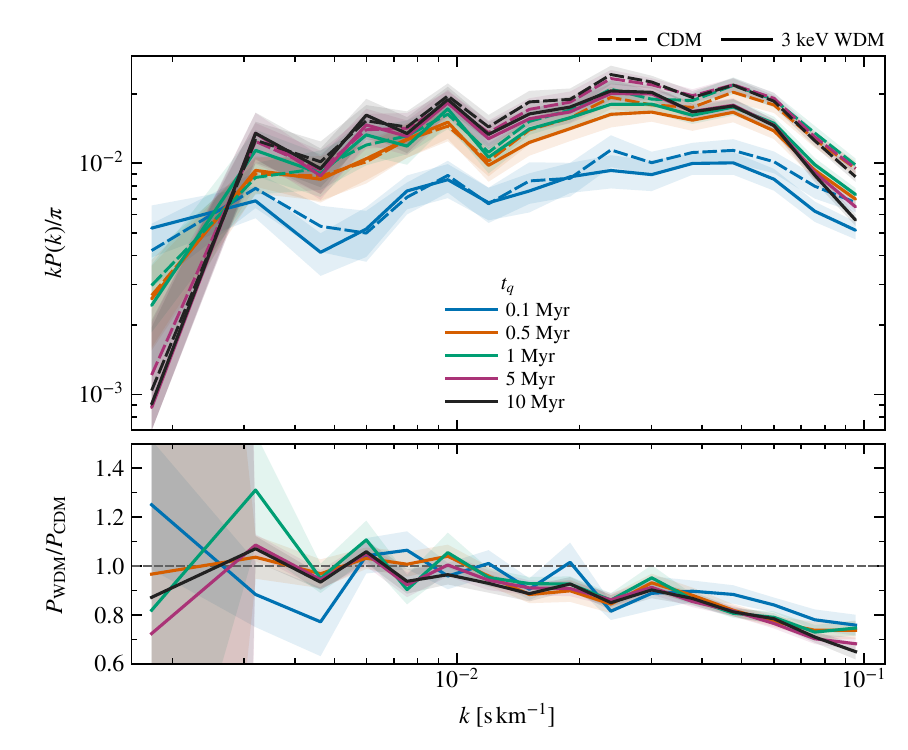}
    \caption{
        Dependence of the mock-observed Ly$\alpha$
        transmitted-flux power spectrum on quasar
        lifetime for CDM and $3\,\mathrm{keV}$ WDM
        at $M_{1450}=-27$.
        Upper panel: $kP_F(k)/\pi$ for
        $t_{\rm q}=0.1$, $0.5$, $1$, $5$, and
        $10\,\mathrm{Myr}$ (different colours).
        Dashed and solid curves correspond to CDM
        and WDM, respectively.
        Lower panel: the corresponding WDM-to-CDM
        power ratios.
        Each model uses 30 coordinate-matched
        sightlines drawn from the fiducial high-mass
        halo sample, processed using the same
        XQR-30-like instrumental configuration
        with $\mathrm{SNR}=30$ as in figure~\ref{fig:noisy_wdm_mass_comparison}.
        Shaded regions and error bars denote the
        estimated uncertainties.}
    \label{fig:noisy_lifetimes_comparison}
\end{figure}

Figure~\ref{fig:noisy_lifetimes_comparison} compares
the recovered CDM and $3\,\mathrm{keV}$ WDM flux
power spectra for quasar lifetimes of
$t_{\rm q}=0.1$, $0.5$, $1$, $5$, and
$10\,\mathrm{Myr}$, at fixed luminosity
$M_{1450}=-27$.

The dependence of the absolute flux power on quasar lifetime
remains apparent in the mock-observed spectra. Over much of the
intermediate-wavenumber range, the spectra at
$t_{\rm q}=0.1\,\mathrm{Myr}$ exhibit lower power than those at
$t_{\rm q}=0.5$--$10\,\mathrm{Myr}$, which retain similar amplitudes
and spectral shapes, consistent with the idealized results in
figure~\ref{fig:fiducial_oqe_comparison}.

The WDM-to-CDM power ratios fluctuate about unity at
$k\lesssim10^{-2}\,\mathrm{s\,km^{-1}}$ and generally decrease
towards smaller scales, reaching approximately $0.6$--$0.8$ at
$k\simeq0.07$--$0.08\,\mathrm{s\,km^{-1}}$. Although the ratios
vary more between quasar lifetimes than in the idealized
measurements, their overall scale dependence remains similar
across the lifetimes considered.

\subsubsection{Quasar luminosity}
\label{subsec:noise_resolution_luminosity}

We next consider the luminosity dependence of the
mock-observed flux power at a fixed quasar lifetime
of $t_{\rm q}=1\,\mathrm{Myr}$. As in
section~\ref{sec:quasar_luminosity_dependence},
we compare CDM with $m_{\rm WDM}=3\,\mathrm{keV}$
for three rest-frame UV absolute magnitudes,
$M_{1450}=-27$, $-25$, and $-23$, retaining the
same high-mass halo selection and observational
processing.

\begin{figure}[tbp]
    \centering
    \includegraphics[width=\textwidth]
    {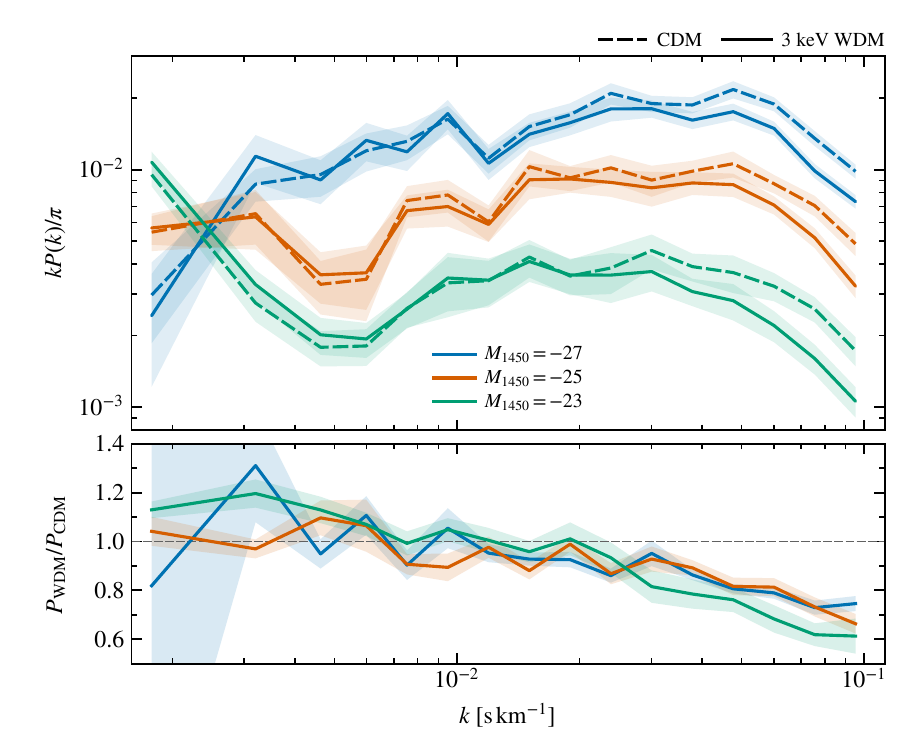}
    \caption{
        Dependence of the mock-observed Ly$\alpha$
        transmitted-flux power spectrum on quasar
        luminosity for CDM and $3\,\mathrm{keV}$ WDM
        at $t_{\rm q}=1\,\mathrm{Myr}$.
        Upper panel: $kP_F(k)/\pi$ for
        $M_{1450}=-27$, $-25$, and $-23$
        (blue, orange, and green, respectively).
        Dashed and solid curves correspond to CDM
        and WDM, respectively.
        Lower panel: the corresponding WDM-to-CDM
        power ratios.
        Each model uses 30 coordinate-matched
        sightlines drawn from the fiducial high-mass
        halo sample, processed using the XQR-30-like
        instrumental configuration with
        $\mathrm{SNR}=30$ described in
        section~\ref{sec:observational_effects}.
        Shaded regions and error bars represent the
        estimated uncertainties.
    }
    \label{fig:noisy_luminosity_comparison}
\end{figure}

As shown in figure~\ref{fig:noisy_luminosity_comparison}, the
luminosity dependence of the absolute flux power is preserved
at intermediate wavenumbers. The power increases with quasar
luminosity, differing by a factor of several between the brightest
and faintest quasars near the broad spectral maximum. This is
consistent with the idealized results, where changes in the
quasar photoionization rate modify the amplitude and spatial
distribution of Ly$\alpha$ transmission fluctuations.

Despite these differences in absolute power, the WDM-to-CDM ratios
remain comparatively similar across the luminosity range considered.
The ratios fluctuate about unity on large scales, with WDM power
predominantly suppressed at
$k\simeq0.04$--$0.08\,\mathrm{s\,km^{-1}}$. The faintest quasar,
$M_{1450}=-23$, exhibits a somewhat larger fractional suppression
towards the upper end of this interval. Together with the lifetime
comparison, these results suggest that the fractional WDM suppression
remains less sensitive to variations in the quasar radiation field
than the absolute flux power over the intermediate-wavenumber range.

\subsection{Dependence on host-halo mass}
\label{subsec:noise_resolution_halo_mass}

We finally compare the two CDM-selected halo populations introduced
in section~\ref{subsec:halo_selection_sightlines}: the fiducial
high-mass sample, spanning
$M_{\rm h}\simeq1.88\times10^{11}$--$1.08\times10^{12}\,M_\odot$,
and the low-mass sample, spanning
$M_{\rm h}\simeq(1.00$--$1.01)\times10^{10}\,M_\odot$.
For each population, we use 30 coordinate-matched sightlines to
compare CDM with WDM models of particle masses $m_{\rm WDM}=4$, $3$,
and $2\,\mathrm{keV}$ at $t_{\rm q}=1\,\mathrm{Myr}$ and $M_{1450}=-27$.

\begin{figure}[tbp]
    \centering
    \includegraphics[width=\textwidth]
    {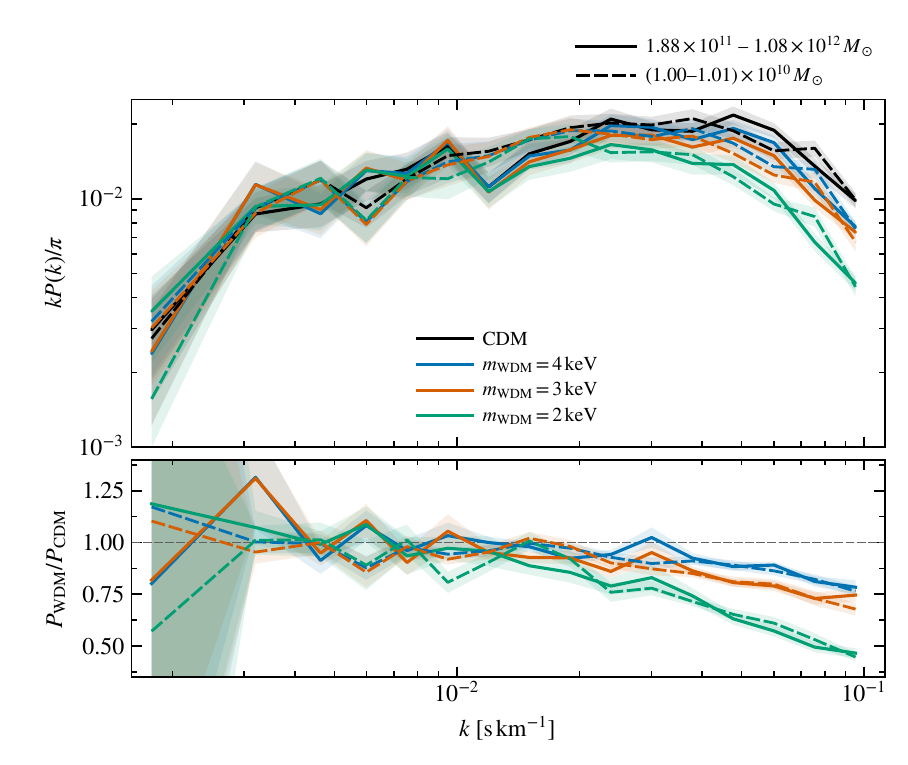}
    \caption{
        Dependence of the mock-observed Ly$\alpha$
        transmitted-flux power spectrum on the
        CDM-selected host-halo population at
        $t_{\rm q}=1\,\mathrm{Myr}$ and $M_{1450}=-27$.
        Upper panel: $kP_F(k)/\pi$ for CDM (black)
        and WDM models with $m_{\rm WDM}=4$, $3$,
        and $2\,\mathrm{keV}$ (blue, orange, and
        green, respectively).
        Solid and dashed curves correspond to the
        high- and low-mass halo samples, spanning
        $M_{\rm h}\simeq1.88\times10^{11}$--$1.08
        \times10^{12}\,M_\odot$ and
        $M_{\rm h}\simeq(1.00$--$1.01)\times10^{10}
        \,M_\odot$, respectively. 
        Each sample comprises 30 coordinate-matched
        sightlines, processed using the same
        XQR-30-like instrumental configuration
        with $\mathrm{SNR}=30$.
        Lower panel: the corresponding WDM-to-CDM
        power ratios evaluated separately for each
        halo population.
        Shaded regions and error bars denote the
        estimated uncertainties.}
    \label{fig:noisy_halo_mass_comparison}
\end{figure}

Figure~\ref{fig:noisy_halo_mass_comparison} shows that, despite the
substantial difference in the characteristic halo masses, the
recovered flux power spectra exhibit comparatively modest differences
in amplitude on large and intermediate scales. The mass-dependent
ordering of the WDM suppression is broadly preserved in both halo
samples, with the $2\,\mathrm{keV}$ model exhibiting the largest
suppression. Over $k\simeq0.04$--$0.08\,\mathrm{s\,km^{-1}}$,
the differences between the power ratios for the two halo populations
are generally smaller than those between the lightest and heaviest
WDM particle masses.

Differences between the halo populations are more apparent in the
lowest-wavenumber bands, where statistical uncertainties are relatively
large. Within the range of stable power estimates, there is no
pronounced modification of the mass-dependent WDM suppression between
the two CDM-selected environments, consistent with the idealized
measurements in section~\ref{sec:halo_mass_dependence}.
    
\subsection{Implications for observational measurements}
\label{subsec:observational_implications}

The mass-dependent suppression of the WDM flux power remains
apparent at $k\simeq0.02$--$0.08\,\mathrm{s\,km^{-1}}$, particularly
for the $2\,\mathrm{keV}$ model. Its comparatively weak dependence
on quasar properties and the CDM-selected halo population is broadly
consistent with the idealized results, although the recovered ratios
exhibit greater statistical fluctuations.

In the absence of observational noise and aliasing, the common
instrumental window function would cancel in the ratio of the WDM
and CDM flux power spectra. Observational noise, however, adds to
the measured power, while instrumental attenuation reduces the
precision with which the intrinsic power can be recovered. The weak
astrophysical dependence of the fractional suppression in the idealized
spectra does not therefore guarantee an equally precise measurement
of the WDM signature in observed spectra.

Table~\ref{tab:noisy_wdm_separation} summarizes the
covariance-weighted separation $D_{\rm sep}$ defined in
equation~\eqref{eq:covariance_weighted_separation}
for the mock-observed spectra. For the fiducial
high-mass halo sample, $D_{\rm sep}$ increases from
$9.35$ for $4\,\mathrm{keV}$ WDM to $17.29$ for
$2\,\mathrm{keV}$ WDM, with a similar trend in the
low-mass halo sample. At fixed $m_{\rm WDM}=3\,\mathrm{keV}$,
the separation increases from $6.92$ at
$t_{\rm q}=0.1\,\mathrm{Myr}$ to $21.31$ at
$t_{\rm q}=5\,\mathrm{Myr}$, before decreasing
slightly at $10\,\mathrm{Myr}$. The dependence on
quasar luminosity is non-monotonic, with
$D_{\rm sep}=13.66$, $6.84$, and $8.63$ for
$M_{1450}=-27$, $-25$, and $-23$, respectively.
These results indicate that, despite the comparatively
weak dependence of the fractional WDM suppression
on quasar properties, the separation relative to
the estimated covariance can vary appreciably.
These values are specific to the adopted mock
observations and bootstrap covariance and should
not be interpreted as formal detection significances.

\begin{table}[t]
    \centering
    \small
    \renewcommand{\arraystretch}{1.18}

    % -------------------------------------------------------
    % Panel (a): WDM particle mass and host-halo mass
    % -------------------------------------------------------
% Panel (a): WDM particle mass and host-halo mass
\begin{tabular*}{0.94\linewidth}{
    @{\extracolsep{\fill}}lccc@{}
}
    \toprule

    \multicolumn{4}{c}{
        \textbf{(a) WDM particle mass and host-halo mass}
    } \\[2pt]

    \multicolumn{4}{c}{
        $t_{\rm Q}=1\,{\rm Myr},\quad M_{1450}=-27$
    } \\[5pt]

    $M_{\rm h}\,[M_\odot]$
        & $m_{\rm WDM}=4$ keV
        & 3 keV
        & 2 keV \\
    \midrule

    $1.88\times10^{11}$--$1.08\times10^{12}$
        & 9.35 & 13.66 & 17.29 \\

    $(1.00\text{--}1.01)\times10^{10}$
        & 9.18 & 12.23 & 15.15 \\

    \bottomrule
\end{tabular*}

    \par\medskip

    % -------------------------------------------------------
    % Panel (b): Quasar lifetime
    % -------------------------------------------------------
    \begin{tabular*}{0.94\linewidth}{
        @{\extracolsep{\fill}}lccccc@{}
    }
        \toprule

        \multicolumn{6}{c}{
            \textbf{(b) Quasar lifetime}
        } \\[2pt]

        \multicolumn{6}{c}{
            $m_{\rm WDM}=3\,{\rm keV},\quad M_{1450}=-27$
        } \\

        \multicolumn{6}{c}{
            $M_{\rm h}\simeq1.88\times10^{11}$--%
            $1.08\times10^{12}\,M_\odot$
        } \\[4pt]

        $t_{\rm Q}\,[{\rm Myr}]$
            & 0.1
            & 0.5
            & 1.0
            & 5.0
            & 10.0 \\
        \midrule

        $D_{\rm sep}$
            & 6.92
            & 10.59
            & 13.66
            & 21.31
            & 20.33 \\

        \bottomrule
    \end{tabular*}

    \par\medskip

    % -------------------------------------------------------
    % Panel (c): Quasar luminosity
    % -------------------------------------------------------
    \begin{tabular*}{0.94\linewidth}{
        @{\extracolsep{\fill}}lccc@{}
    }
        \toprule

        \multicolumn{4}{c}{
            \textbf{(c) Quasar luminosity}
        } \\[2pt]

        \multicolumn{4}{c}{
            $m_{\rm WDM}=3\,{\rm keV},\quad
            t_{\rm Q}=1\,{\rm Myr}$
        } \\

        \multicolumn{4}{c}{
            $M_{\rm h}\simeq1.88\times10^{11}$--%
            $1.08\times10^{12}\,M_\odot$
        } \\[4pt]

        $M_{1450}$
            & $-27$
            & $-25$
            & $-23$ \\
        \midrule

        $D_{\rm sep}$
            & 13.66
            & 6.84
            & 8.63 \\

        \bottomrule
    \end{tabular*}

    \caption{
        Covariance-weighted separation $D_{\rm sep}$ between
        the CDM and WDM Ly$\alpha$ transmitted-flux power
        spectra obtained from XQR-30-like mock observations
        incorporating instrumental broadening, spectral
        pixelization, and Gaussian noise.
        Panel (a) shows the dependence on WDM particle mass
        and CDM-selected host-halo mass, while panels (b)
        and (c) show the dependence on quasar lifetime and
        luminosity, respectively, for the 3 keV WDM model.
        Each comparison uses 30 coordinate-matched sightlines
        with ${\rm SNR}=30$ and nine science bands lying
        entirely within
        $0.01\leq k\leq0.1\,{\rm s\,km^{-1}}$.
        The fiducial 3 keV result is repeated in each panel
        for reference.}
    \label{tab:noisy_wdm_separation}
\end{table}

The instrumental configuration considered here
has a velocity-space Nyquist wavenumber of
\begin{equation}
    k_{\rm Nyq} =
    \frac{\pi}{\Delta v_{\rm pix}}\simeq0.31\,\mathrm{s\,km^{-1}}.
\end{equation}
However, the maximum wavenumber at which the
intrinsic flux power can be reliably recovered
is substantially smaller than this nominal
sampling limit. Indeed, the strong attenuation
of the flux power by the instrumental window
coincides with the onset of unstable power
estimates at $k\gtrsim0.1\,\mathrm{s\,km^{-1}}$.

This limitation is particularly relevant for
constraining WDM particle mass, since the
idealized measurements in
section~\ref{sec:wdm_mass_dependence} exhibit
their largest separation between dark-matter
models at $k\simeq0.1$--$0.3\,\mathrm{s\,km^{-1}}$.
Spectroscopic observations at sufficiently high
resolution and signal-to-noise ratio are
therefore important for exploiting the
small-scale information encoded in quasar
proximity zones.

A quantitative forecast of the sensitivity
to WDM particle mass requires validation of
the power spectrum recovery in the presence
of instrumental smoothing and noise, together
with a consistent treatment of the covariance
between wavenumber bands and the dependence
on the astrophysical parameters. Such an
analysis should additionally use identical
sightline samples for the idealized and
mock-observed spectra to disentangle the
effects of observational processing from
those of sightline sample variance.

\section{Discussion and conclusions}
\label{sec:discussion_conclusions}

In this work, we have investigated whether the imprint of warm dark matter
(WDM) on small-scale structure remains discernible in the Ly$\alpha$
transmission of quasar proximity zones at $z=6$ after the IGM has undergone
photoheating and pressure smoothing. Using cosmological hydrodynamical
simulations from the {\sc Sherwood--Relics} suite \cite{Puchwein2023},
together with time-dependent one-dimensional radiative transfer, we find
a characteristic, mass-dependent suppression of the transmitted-flux
power relative to CDM. For our fiducial quasar parameters of
$t_{\rm q}=1\,\mathrm{Myr}$ and $M_{1450}=-27$, the suppression reaches
approximately $20$, $40$, and $60$ per cent for thermal-relic WDM particle
masses of $4$, $3$, and $2\,\mathrm{keV}$, respectively, at
$k\simeq0.1$--$0.3\,\mathrm{s\,km^{-1}}$.

Our results extend the investigation of Davies \& Hennawi
\cite{DaviesHennawi2023}, who demonstrated the sensitivity of proximity-zone
transmission statistics to dark matter free streaming in an initially cold
and neutral IGM at $z=7.5$. In previously photoheated regions, gas pressure
can substantially suppress small-scale baryonic structure
\cite{GnedinHui1998,Kulkarni2015,Puchwein2023}, potentially reducing the
sensitivity of the transmitted flux to the underlying dark matter
distribution. Although quasar irradiation restores measurable transmission
in otherwise highly opaque regions of the IGM, it cannot recover density
fluctuations that have already been erased by gas pressure. The persistence
of the WDM signature in our calculations therefore indicates that, for the
adopted thermal history and WDM models, sufficient differences in the gas
structure survive to affect the proximity-zone transmission. While
differences in redshift, thermal history, and WDM particle mass preclude a
direct quantitative comparison with the earlier study, our findings extend
the applicability of this approach to previously photoheated regions of
the IGM. This is particularly relevant given the greater abundance of
quasars at $z\simeq6$ compared to higher redshifts
\cite{Schindler2023,Matsuoka2023}.

Previous studies of the conventional Ly$\alpha$ forest at
$z\simeq5$ have also found substantial small-scale flux-power
suppression in WDM models \cite{Viel2013,Bolton2017,Irsic2024}.
In particular, the $3.5\,\mathrm{keV}$ WDM model examined
in \cite{Bolton2017} exhibits appreciable suppression
at high wavenumbers. The suppression found in our
$z=6$ proximity-zone calculations is therefore not
necessarily larger than that obtained in conventional
forest studies at lower redshift. Differences in the
WDM particle masses, IGM thermal histories, probed
wavenumbers, and flux statistics prevent a direct
quantitative comparison. Establishing whether
proximity-zone flux power is intrinsically more
sensitive to WDM at $z=6$ would require a comparison
using matched dark matter models and consistent
statistical definitions.

The suppression of the flux power cannot, however, be interpreted simply
as a direct mapping of the suppression in the underlying matter power
spectrum. Differences in the distribution of neutral hydrogen can also
modify the attenuation of quasar ionizing radiation and hence the
subsequent ionization structure of the IGM. 
Previous work has also shown that WDM-dependent gas
clumping can modify the ionizing-photon mean free path
at $z=6$, with the magnitude of the difference depending
on the thermal and reionization histories
\cite{Cain2023MFP}.
Our comparison of the ionization response along a representative
coordinate-matched sightline illustrates a possible local effect of
differential attenuation, not a measurement of the IGM mean free path.

In particular, our simulations do not include the
large-scale neutral islands considered in the
reionization models studied in \cite{Cain2023MFP}. The
sensitivity to the pre-quasar hydrogen ionization state examined in
appendix~B further highlights the role of the radiative-transfer initial
conditions. A more systematic analysis of the density, temperature, and
ionization fields would be required to establish the relative
contributions of these effects to the ensemble flux-power suppression.

Despite this dependence on the physical state of the IGM, the fractional
WDM suppression is comparatively insensitive to the quasar properties and
host environments explored here. For the $3\,\mathrm{keV}$ model, the
suppression persists over two orders of magnitude in quasar lifetime and
across a factor of approximately $40$ in luminosity, despite appreciable
changes in the absolute flux power. The mass-dependent ordering of the WDM
power relative to CDM is also preserved across the two CDM-selected halo
populations, and a comparison using independently selected WDM haloes
yields a similar suppression for the fiducial $3\,\mathrm{keV}$ model.
These results suggest that part of the astrophysical dependence of the
absolute flux power cancels in the WDM-to-CDM ratio. Since this ratio is
a diagnostic of the matched simulation comparison rather than a directly
observable quantity, its relative insensitivity to quasar properties does
not necessarily imply weak degeneracies between these properties and
WDM particle mass in an observational analysis.

The interpretation of the measured power also depends on the choice of
flux statistic. Unlike conventional Ly$\alpha$ forest analyses
\cite{McDonald2006,Karacayli2020}, we apply a pixel-space quadratic
estimator directly to the transmitted flux, without subtracting or
normalizing by the mean transmission. The resulting band powers retain
information about both the radial transmission profile and the
fluctuations around it. Although the controlled recovery tests support
the numerical implementation of the estimator for its specified
population targets on finite, non-periodic sightlines, the band powers
should be interpreted as scale-dependent summary statistics of a
non-stationary flux field rather than as the power spectrum of a
statistically homogeneous field. Consistent application of this estimator
to simulated and observed spectra will therefore be important for
subsequent inference.

Our XQR-30-like mock-observational analysis,
adopting a spectral resolution of
$\mathrm{FWHM}=30\,\mathrm{km\,s^{-1}}$
and $\mathrm{SNR}=30$
\cite{Dodorico2023}, indicates that the
mass-dependent WDM suppression remains discernible
at $k\simeq0.02$--$0.08\,\mathrm{s\,km^{-1}}$,
particularly for the lightest WDM model. However, instrumental broadening and observational noise limit the
recovery of the flux power at higher wavenumbers, precisely where the
idealized spectra exhibit the largest differences between the dark
matter models ($k\simeq0.1$--$0.3\,\mathrm{s\,km^{-1}}$). High spectral
resolution and signal-to-noise ratio are therefore important for
exploiting this information. The present comparison also involves a
reduced sightline sample and does not establish the statistical
significance with which different dark matter models could be
distinguished using existing quasar samples. The covariance-weighted separations reported in
table~\ref{tab:noisy_wdm_separation} further show
that the distinguishability of CDM and WDM under
the adopted mock-observational conditions depends
on quasar lifetime and luminosity, even when
their fractional flux-power differences exhibit
similar scale dependence.

An important limitation of the present analysis is the adopted prior
thermal and ionization history of the IGM. Variations in the timing and
spatial morphology of hydrogen reionization, and in the associated energy
deposited into the gas, can modify both pressure smoothing and thermal
broadening \cite{Nasir2016,Garzilli2019,Puchwein2023,Irsic2024}. We have
not quantified the degeneracy between these effects and WDM free
streaming. Furthermore, our radiative-transfer calculations neglect the
hydrodynamical response of the gas to quasar photoheating and assume a
constant quasar luminosity, whereas more complex emission histories may
produce different transmission and ionization structures
\cite{Davies2020,ChenGnedin2021,Satyavolu2023}. The finite simulation
volume and restricted redshift and WDM particle-mass ranges further
limit the generality of our conclusions, with the sightline bootstrap
uncertainties not accounting for the full cosmic variance associated
with independent cosmological realizations.

Throughout this work, we fix the quasar ionizing spectral
index at $\alpha_{\rm ion}=1.7$. At fixed UV luminosity,
a harder ionizing spectrum (smaller $\alpha_{\rm ion}$)
provides more photons above the He\,{\sc ii} ionization
threshold, potentially increasing photoheating of the
surrounding IGM \cite{Bolton2009}. The resulting increase
in gas temperature and thermal broadening may suppress
small-scale Ly$\alpha$ transmitted-flux power, partially
mimicking the effect of dark matter free streaming.
Quantifying this potential degeneracy between the
ionizing spectral index and WDM particle mass will
therefore be important for future observational
applications of this statistic.

A quantitative assessment of the sensitivity of proximity-zone flux
power to WDM particle mass will require joint modelling of dark matter,
IGM thermal and ionization histories, and quasar properties. Extending
the simulation suite to larger WDM particle masses will be particularly
important for assessing the sensitivity of this statistic in the mass
range permitted by existing Ly$\alpha$ forest constraints
\cite{Garzilli2021,Irsic2024}. Such an analysis should also incorporate
wavelength-dependent spectral resolution and noise, continuum
uncertainties, and masking of contaminating absorption features.
Validation of the estimator under these conditions and a consistent
treatment of the band-power covariance will be necessary for constructing
a likelihood for the observed flux power and marginalizing over the
relevant uncertainties. Exploring the redshift evolution of this
statistic would further help establish its complementarity with
conventional Ly$\alpha$ forest measurements at lower redshifts.

In conclusion, our results demonstrate that quasar proximity-zone
transmission retains appreciable sensitivity to dark matter free
streaming even after the IGM has undergone photoheating and pressure
smoothing. Although further modelling is required to quantify this
sensitivity in observational data, proximity-zone flux power provides
a promising complementary probe of small-scale matter structure at
redshifts where the conventional Ly$\alpha$ forest becomes increasingly
saturated.

\appendix

\section{Effect of halo-position choice in the matched CDM--WDM analysis}
\label{app:halo_position_choice}

Although the CDM and WDM simulations share matched initial Fourier
phases, differences in their nonlinear evolution can lead to shifts
in halo positions and changes in the relative ranking of halo masses.
In our fiducial analysis, the 100 most massive CDM halos determine
the sightline origins in both cosmologies, ensuring identical
extraction coordinates. An alternative is to extract the WDM
sightlines using the positions of the 100 most massive halos
identified independently in the WDM simulation. We investigate
whether this choice significantly affects the recovered
transmitted-flux power spectrum and the inferred CDM--WDM
differences.

We perform this comparison for the $m_{\rm WDM}=3\,\mathrm{keV}$
model, using the top-100 halo samples at a fixed quasar
lifetime of $t_{\rm q}=1\,\mathrm{Myr}$ and luminosity
$M_{1450}=-27$. The radiative-transfer parameters and
power-spectrum estimation procedure are kept unchanged.
We compare the fiducial WDM spectrum obtained using CDM halo
coordinates, $P_F^{\rm WDM,CDMpos}(k)$, with the alternative
spectrum extracted around the independently selected WDM halos,
$P_F^{\rm WDM,WDMpos}(k)$. Both are compared against the same
fiducial CDM power spectrum, $P_F^{\rm CDM}(k)$.

\begin{figure}[tbp]
    \centering
    \includegraphics[width=\textwidth]
    {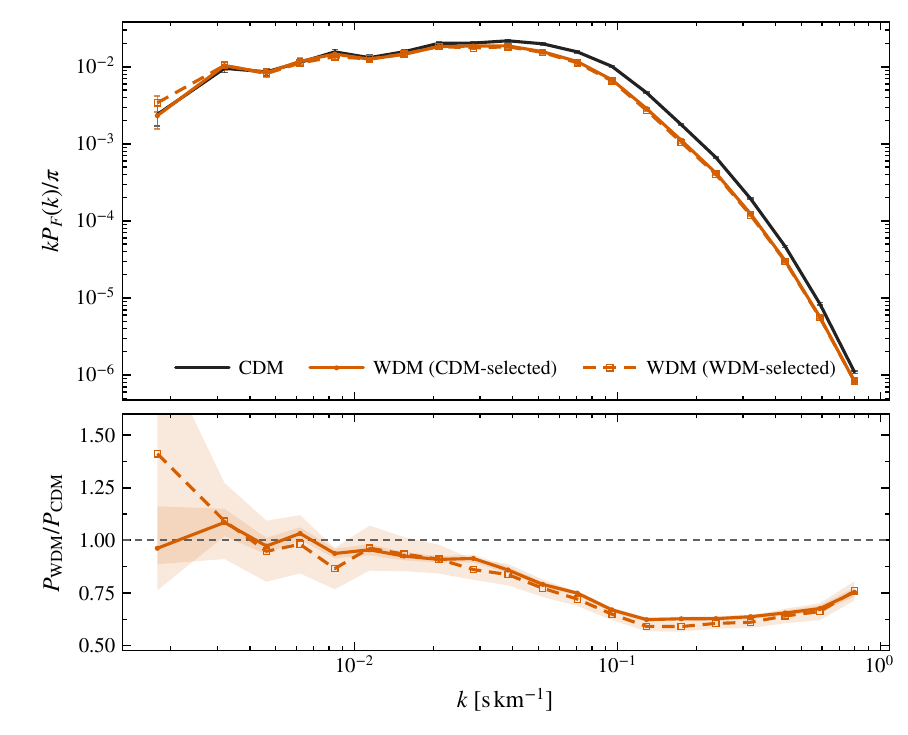}
    \caption{
        Dependence on halo selection and sightline origin for $3\,\mathrm{keV}$ WDM at $t_{\rm q}=1\,\mathrm{Myr}$ and $M_{1450}=-27$. Upper panel: $kP_F(k)/\pi$ for CDM (black), WDM extracted at CDM-selected halo positions (red solid), and WDM extracted at independently selected WDM halo positions (blue dashed). Lower panel: their respective WDM/CDM ratios. Upper-panel shading and whiskers show Fisher and bootstrap uncertainties, respectively; lower-panel shading shows ratio uncertainties.
    }
    \label{fig:halo_position_comparison}
\end{figure}

Figure~\ref{fig:halo_position_comparison} shows that the two
WDM power spectra are remarkably similar across most of the
measured wavenumber range. Both exhibit approximately the same
broad maximum at
$k\sim2\times10^{-2}\,\mathrm{s\,km^{-1}}$ and follow
nearly identical declines towards higher wavenumbers.
Their ratios to the CDM spectrum also closely track one
another, remaining near unity at low and intermediate
wavenumbers before exhibiting a common suppression at
$k\gtrsim3\times10^{-2}\,\mathrm{s\,km^{-1}}$.
The ratios reach approximately $0.6$--$0.7$ over the
higher-$k$ range, with little separation between the
two WDM selections.

The most noticeable difference occurs in the lowest-wavenumber
band, where the WDM-halo-centred sample exhibits a larger
power ratio than the CDM-halo-centred sample. However, the
uncertainties in this band are substantial, and the difference
does not persist over the remaining wavenumber range.
In particular, the characteristic suppression of WDM flux
power relative to CDM at intermediate and high $k$ is
essentially unchanged.

These results indicate that the principal CDM--WDM
flux-power difference at the chosen quasar lifetime is
robust against the alternative halo selection and centring
considered here. Since the independently selected WDM halo
sample need not contain precisely the same physical halos as
the CDM-selected sample, this comparison does not isolate
halo-centre displacements alone; it also includes possible
differences in the selected halo populations. Nevertheless,
the close agreement demonstrates that the inferred
intermediate- and high-$k$ suppression is not appreciably
altered by this alternative sightline construction.
The comparison is restricted to the $3\,\mathrm{keV}$ model
at $t_{\rm q}=1\,\mathrm{Myr}$ and should not be assumed
to establish the same robustness at all quasar lifetimes.

% -----------------------------------------------------------------------------
% APPENDIX B
% -----------------------------------------------------------------------------

\section{Sensitivity to radiative-transfer initial conditions and auxiliary diagnostics}
\label{app:rt_initial_conditions}

\subsection{Dependence on the pre-quasar neutral fraction}
\label{sec:xhi_control}

The fiducial results in
section~\ref{sec:fiducial_wdm_signature}
show that the WDM transmitted-flux power is suppressed
relative to CDM over intermediate and small scales,
with a comparatively weak dependence on quasar lifetime.
The suppression is somewhat weaker for the youngest
quasar, but the WDM-to-CDM power ratio remains below
unity over the wavenumber range where the suppression
is most pronounced. The results of
section~\ref{sec:halo_mass_dependence} further indicate
that this behaviour is relatively insensitive to the
CDM-selected host-halo population.

The transmitted-flux power nevertheless depends on
the pre-quasar ionization state and its subsequent
evolution under quasar irradiation. To investigate
the sensitivity of the WDM-to-CDM flux-power ratio
to the initial hydrogen ionization state, we repeat
the fiducial high-mass analysis after imposing a
fully neutral initial condition in both the CDM
and WDM sightlines,
\begin{equation*}
x_{\rm HI}(r,t=0)=1.
\end{equation*}
The density, temperature, and peculiar velocity
fields are retained from the original $z=6$
hydrodynamical simulations. This experiment
therefore modifies the initial hydrogen ionization
state without removing the effects of the preceding
photoheating and pressure smoothing on the gas
distribution.

\begin{figure}[tbp]
    \centering
    \includegraphics[width=\textwidth]
    {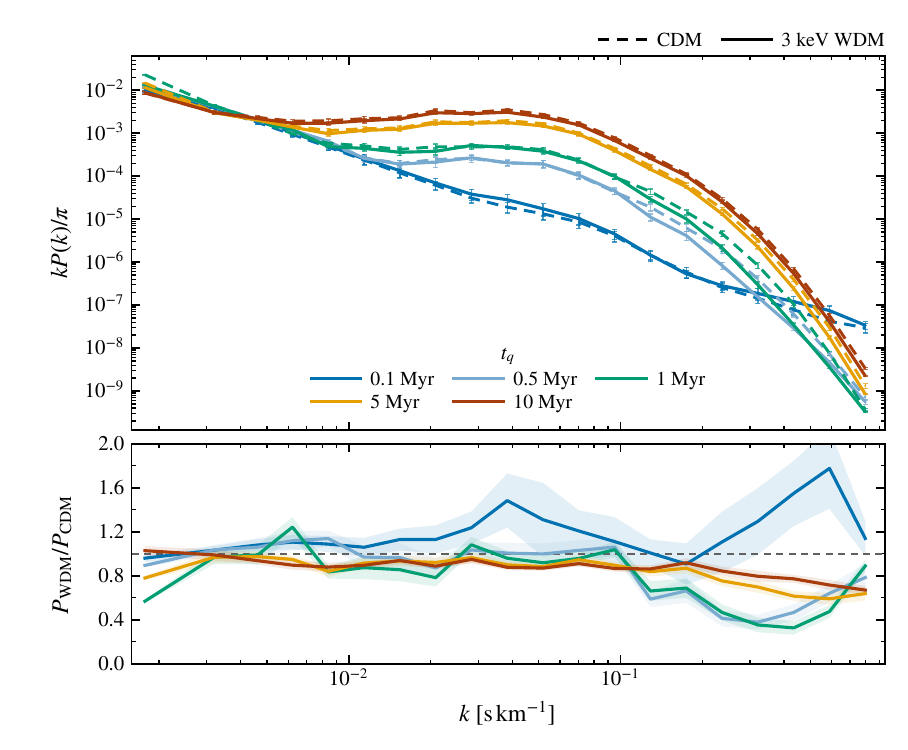}
    \caption{
        Flux power after setting the pre-quasar neutral-hydrogen fraction to $x_{\rm HI}(r,0)=1$ in both CDM and $3\,\mathrm{keV}$ WDM for the top-100 halo sample at $M_{1450}=-27$. Upper panel: $kP_F(k)/\pi$ for five quasar lifetimes (colours), with CDM dashed and WDM solid. Lower panel: matched WDM/CDM ratios and the unity reference. Fisher uncertainties are shaded in the upper panel, bootstrap uncertainties are shown by whiskers, and ratio uncertainties are shaded below.
    }
    \label{fig:xhi1_oqe_comparison}
\end{figure}

Figure~\ref{fig:xhi1_oqe_comparison} shows the
transmitted-flux power spectra and WDM-to-CDM ratios
obtained after imposing a fully neutral initial
hydrogen state. The resulting scale dependence
differs appreciably from that of the fiducial
calculation shown in
figure~\ref{fig:fiducial_oqe_comparison}.
In the fiducial case, the WDM-to-CDM ratios follow
similar trends across quasar lifetimes, with
systematic suppression emerging towards higher
wavenumbers. In contrast, the fully neutral
initialization produces a more pronounced
dependence on quasar lifetime, particularly
for the youngest quasar.

At $t_{\rm q}=0.1\,{\rm Myr}$, the WDM-to-CDM
power ratio rises above unity over part of the
intermediate-wavenumber range, reaching
$\mathcal{R}(k)\simeq1.5$ around
$k\simeq0.03$--$0.06\,{\rm s\,km^{-1}}$.
The ratio subsequently decreases towards unity
before rising again at the highest wavenumbers,
where it reaches approximately $1.8$.
This contrasts with the fiducial calculation,
in which the corresponding ratio remains below
unity over the intermediate- and high-wavenumber
ranges. The high-wavenumber upturn in the fully
neutral case occurs where the absolute flux
power is strongly suppressed and should therefore
be interpreted cautiously.

For $t_{\rm q}=0.5$, $1$, $5$, and
$10\,{\rm Myr}$, the fully neutral calculations
generally yield ratios close to unity over
the lower and intermediate wavenumbers,
although localized deviations are present.
At $k\gtrsim0.1\,{\rm s\,km^{-1}}$, the
WDM power is predominantly suppressed
relative to CDM, with the magnitude and
scale dependence of the suppression varying
between lifetimes. The distinct behaviour
of the $0.1\,{\rm Myr}$ case indicates that
the sensitivity to the imposed initial
ionization state is particularly pronounced
at early quasar ages. However, the excursions
above unity should not be interpreted as
statistically significant WDM enhancement
without further assessment of their
uncertainties and numerical convergence.

These results are relevant when comparing
our calculations with the pre-reionization
quasar-proximity-zone study of Davies \&
Hennawi \cite{DaviesHennawi2023}. Their
analysis considered initially cold and
neutral gas at $z=7.5$, without the
preceding ultraviolet-background
photoheating included in our simulations.
For longer quasar lifetimes, our fully
neutral calculation also exhibits
suppression of WDM transmitted-flux
power relative to CDM over intermediate
and small scales. However, suppression
is already present in our fiducial
calculation, and the fully neutral
experiment additionally produces a
distinctive enhancement of the flux
power for the youngest quasar.

The two calculations should not be
expected to agree quantitatively.
Apart from the different redshifts and
WDM particle masses, imposing
$x_{\rm HI}=1$ in our radiative-transfer
post-processing does not reproduce
the physical conditions of an IGM
that has never undergone reionization
heating. The underlying density,
temperature, and velocity fields retain
the prior hydrodynamical and thermal
evolution of the Sherwood--Relics
simulations. Our experiment therefore
tests the response to an imposed
ionization initial condition rather
than reconstructing a genuinely
pre-reionization medium.

Overall, the comparison demonstrates
that the relation between the suppression
of small-scale matter fluctuations in WDM
and the resulting Ly$\alpha$ transmitted-flux
power depends on the initial ionization
conditions and their subsequent evolution
under quasar irradiation. In particular,
the more pronounced lifetime dependence
and the excursions above unity in the
fully neutral experiment show that
small-scale matter-power suppression
does not necessarily produce an
equivalent suppression of the
transmitted-flux power at every
quasar age and wavenumber.

Nevertheless, this experiment does not
isolate the contribution of the original
CDM--WDM differences in the pre-quasar
neutral-hydrogen fractions. Setting
$x_{\rm HI}=1$ changes the initial
hydrogen ionization state in both
cosmologies and consequently alters
their subsequent radiative-transfer
evolution. Establishing the physical
origin of the changes in the flux-power
ratio would require a more detailed
separation of the effects of the
initial density, temperature, and
ionization fields.

\subsection{Effect of helium initial conditions on the flux power spectrum}
\label{app:helium_initial_conditions}

To investigate the sensitivity of our results to the assumed
initial helium ionization state, we repeat the radiative transfer
calculations for CDM and WDM ($m_{\mathrm{WDM}}=3\,\mathrm{keV}$)
using three different helium ionization prescriptions. We fix
the redshift at $z=6$, the quasar lifetime at
$t_Q=1\,\mathrm{Myr}$, and the quasar luminosity at
$M_{1450}=-27$.

In all three cases, the initial neutral helium fraction is
set equal to the initial neutral hydrogen fraction,
$x_{\mathrm{HeI},0}=x_{\mathrm{HI},0}$, while the remaining
helium is distributed between He II and He III according to
\begin{equation}
\begin{aligned}
x_{\mathrm{HeII},0}
    &= (1-f_{\mathrm{HeIII}})(1-x_{\mathrm{HI},0}),\\
x_{\mathrm{HeIII},0}
    &= f_{\mathrm{HeIII}}(1-x_{\mathrm{HI},0}).
\end{aligned}
\end{equation}
We consider three prescriptions: \textit{matched hydrogen}
($f_{\mathrm{HeIII}}=0$), in which all helium not in He I
is singly ionized; \textit{moderate pre-ionization}
($f_{\mathrm{HeIII}}=0.1$), in which 10\% of the non-neutral
helium is doubly ionized; and \textit{strong pre-ionization}
($f_{\mathrm{HeIII}}=0.5$), in which 50\% of the non-neutral
helium is doubly ionized. The latter provides a more extreme
test of the sensitivity to the initial helium ionization state.

\begin{figure}[t]
    \centering
    \includegraphics[width=\linewidth]
    {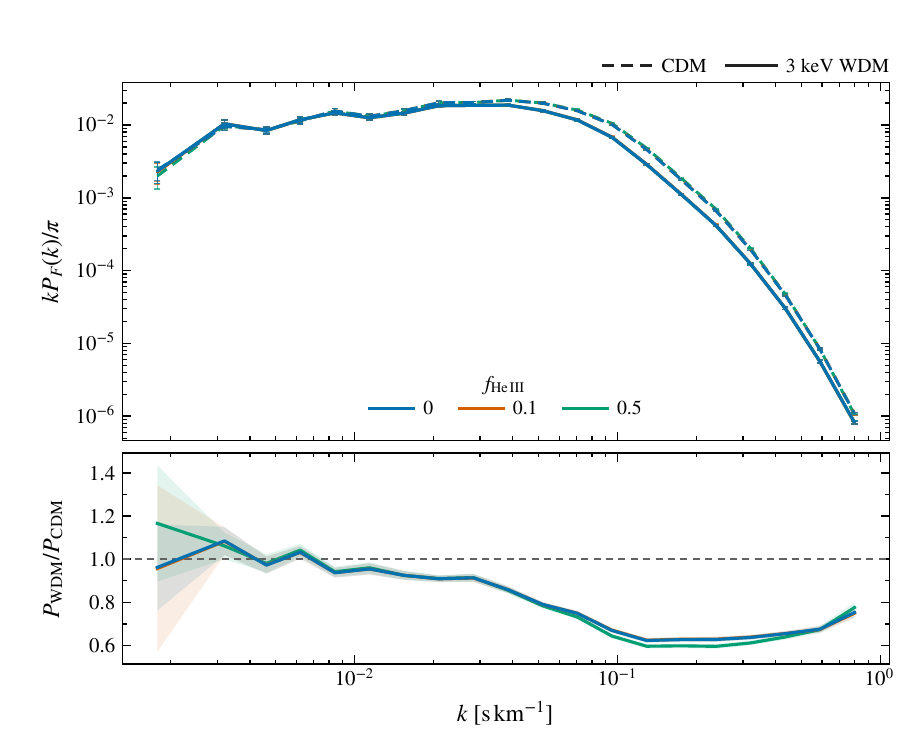}
    \caption{
        Effect of the pre-quasar helium ionization state on the transmitted-flux power for CDM and $3\,\mathrm{keV}$ WDM at $z=6$, $t_{\rm q}=1\,\mathrm{Myr}$, and $M_{1450}=-27$. Upper panel: $kP_F(k)/\pi$ for the three helium initialization prescriptions described in the text, with CDM dashed and WDM solid. Lower panel: corresponding WDM/CDM power ratios.
    }
    \label{fig:helium_initial_conditions}
\end{figure}

Figure~\ref{fig:helium_initial_conditions} shows that the
resulting flux power spectra are nearly indistinguishable
across the three initial helium prescriptions for both
CDM and WDM. In particular, the WDM-to-CDM power-spectrum
ratios exhibit negligible variation between the different
helium initialization schemes. The suppression of power
in WDM relative to CDM at smaller scales remains
essentially unchanged, while the minor differences at
the largest scales are small compared to the associated
uncertainties.

These results indicate that the relative difference
between the CDM and WDM flux power spectra is insensitive
to the assumed initial helium ionization state over the
range of prescriptions considered. Thus, the WDM signature
identified in our analysis is robust against these
variations in the pre-quasar helium ionization conditions.
\label{sec:physical_origin}

\section{Optimal quadratic estimator validation}

\label{app:oqe_validation}

\subsection{Stationary Gaussian validation}
\label{app:stationary_oqe_validation}

We first test the OQE using a simple stationary Gaussian field
with a prescribed Lorentzian power spectrum. We generate
30 independent datasets, each containing 100 sightlines with
$N_{\rm pix}=1024$ pixels and a velocity spacing
$\Delta v=5.7544\,\mathrm{km\,s^{-1}}$. The input field has zero
mean and a Lorentzian covariance, with no imposed radial
variation in its statistical properties. The Gaussian
realizations are generated directly from the corresponding
finite-interval covariance matrix, without assuming periodic
boundary conditions. No observational noise is added to the
realizations, and a nominal $\mathrm{SNR}=10^8$ is adopted
in the covariance model.

For this test, we independently calculate the population
band-power target by solving the expected Gaussian likelihood
equations for the stationary covariance model used by the
estimator. This provides a deterministic reference against
which the recovered OQE band powers can be compared, without
using measurements from the generated realizations.

\begin{figure}[tbp]
    \centering
    \includegraphics[width=\textwidth]
    {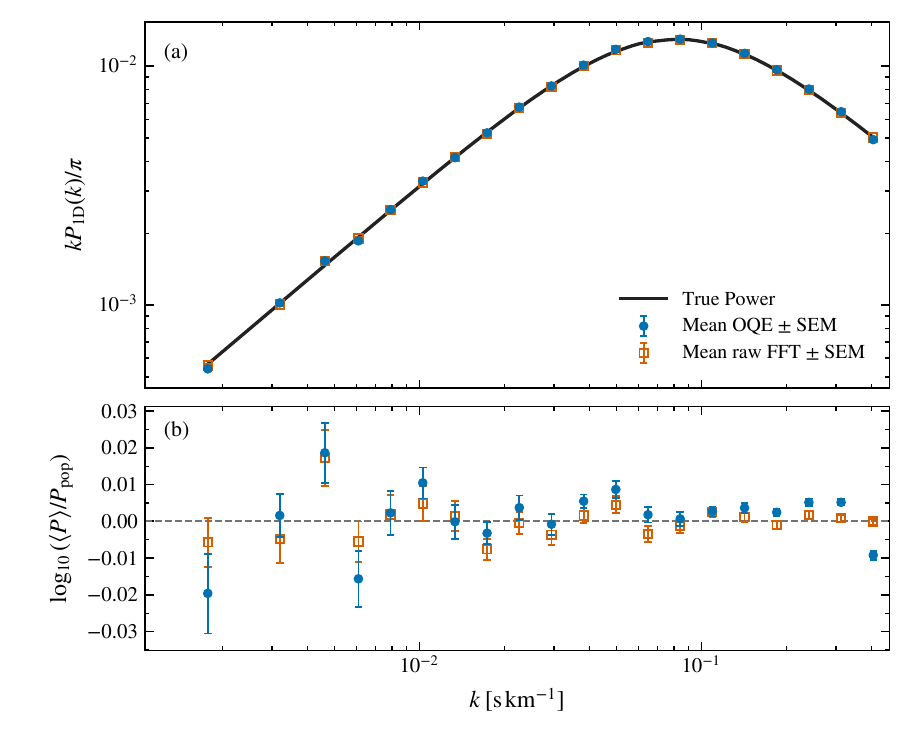}
    \caption{
        Preliminary validation of the OQE using 30 independent
        datasets of 100 stationary Gaussian sightlines each,
        generated from a Lorentzian input power spectrum.
        Upper panel: independently calculated population
        band-power target (black), ensemble-mean OQE estimates
        (blue circles), and ensemble-mean raw FFT estimates
        (orange squares). Error bars indicate the standard
        errors of the means across independent datasets.
        Lower panel: logarithmic ratios of the recovered
        band powers to the population target, with the dashed
        horizontal line indicating exact agreement.
    }
    \label{fig:app_stationary_oqe_validation}
\end{figure}

As shown in figure~\ref{fig:app_stationary_oqe_validation},
the ensemble-mean OQE closely recovers the independently
calculated population target over the wavenumber range
considered, with relatively small deviations in individual
bands. The raw FFT estimates also follow the reference
spectrum closely. This provides an initial consistency
check of the estimator under controlled stationary Gaussian
conditions, before considering the additional complications
introduced by the radially varying transmission field of
a quasar proximity zone.

\subsection{Proximity-zone-like validation}
\label{app:nonstationary_oqe_validation}

We test the direct-flux optimal quadratic estimator (OQE) using
controlled, non-periodic Gaussian mock sightlines with a prescribed
radial transmission profile. We generate 30 independent datasets, each
containing 100 sightlines of $N_{\rm pix}=2048$ pixels separated by
$\Delta v=2.8772139601\,\mathrm{km\,s^{-1}}$; each sightline
therefore spans $L_v=N_{\rm pix}\Delta v\simeq
5892.5\,\mathrm{km\,s^{-1}}$. The construction is designed to mimic
the non-stationary mean transmission and changing fluctuation amplitude
of a proximity zone without relying on a particular hydrodynamical or
radiative-transfer realization.

We begin with a zero-mean, stationary Gaussian field $g(v)$ whose
band-limited input power spectrum is
\begin{equation}
    P_g(k)=\frac{p_0}{1+(k/k_0)^2},
    \qquad k_0=0.15\,k_{\rm Nyq},
    \qquad k_{\rm Nyq}=\frac{\pi}{\Delta v},
    \label{eq:app_mock_input_spectrum}
\end{equation}
with $p_0=1$ in the numerical units of the generator. Its finite-grid
covariance is specified by
$C_{g,ij}=\pi^{-1}\int_0^{k_{\rm Nyq}}
P_g(k)\cos[k(v_i-v_j)]\,\mathrm{d}k$.
This integral is evaluated for the grid separations directly, without
periodically identifying the ends of the sightline. Gaussian
realizations are obtained from a Cholesky factorization
$\mathbf C_g=\mathbf L\mathbf L^{\rm T}$, by drawing
$\mathbf g=\mathbf L\mathbf z$ with
$\mathbf z\sim\mathcal N(\mathbf 0,\mathbf I)$.

To introduce a smooth proximity-zone-like radial profile, define
\begin{equation}
    w(v)=\frac{1}{2}\left[1-\tanh\!\left(
       \frac{v-v_z}{2\Delta_z}\right)\right],
    \qquad
    \mu(v)=F_{\rm out}+
    (F_{\rm in}-F_{\rm out})w(v),
    \label{eq:app_mock_mean_profile}
\end{equation}
where $F_{\rm in}=0.65$, $F_{\rm out}=0.035$,
$v_z=0.38L_v$, and $\Delta_z=0.055L_v$. We similarly vary the
fluctuation scale as
$\sigma(v)=\sigma_{\rm out}+
(\sigma_{\rm in}-\sigma_{\rm out})w(v)$,
with $\sigma_{\rm in}=0.035$ and $\sigma_{\rm out}=0.004$.
The transmitted-flux mocks are then constructed as
\begin{equation}
    F_s(v_i)=\mu(v_i)+A(v_i)g_s(v_i),
    \qquad
    A(v_i)=\frac{\sigma(v_i)}{\sqrt{C_{g,ii}}},
    \label{eq:app_mock_flux_generation}
\end{equation}
where $s$ labels independent sightlines. The nonzero mean and
radius-dependent amplitude make $F_s$ non-stationary even though its
latent Gaussian field is stationary. No additive observational noise
is drawn into these mock flux arrays. For consistency with the OQE
working model, a diagonal noise covariance corresponding to
$\mathrm{SNR}=1000$ is nevertheless included in the estimator and in
the population calculation below.

\begin{figure}[tbp]
    \centering
    \includegraphics[width=\textwidth]
    {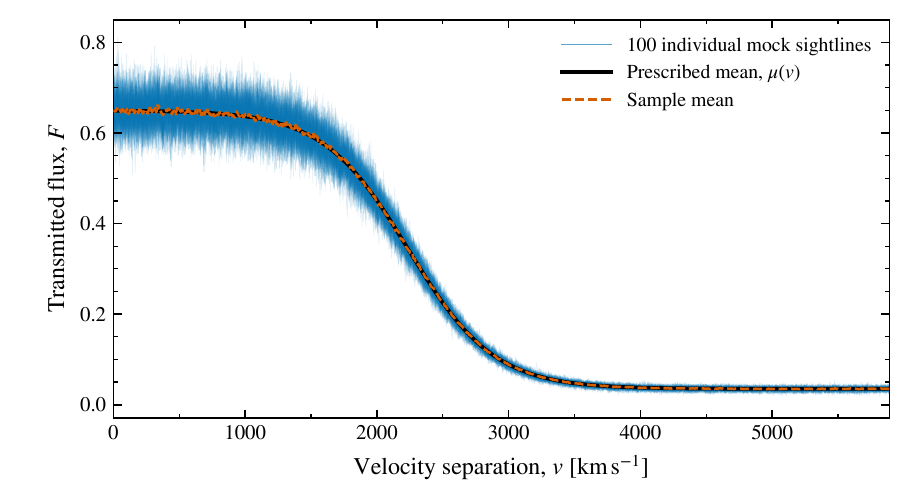}
    \caption{
        One realization of 100 simulated non-periodic proximity-zone sightlines, showing the prescribed radial transmission decline and spatially varying fluctuation amplitude. Thin blue lines denote individual mock flux records and the black line their sample mean. The ensemble contains 30 independent realizations of 100 sightlines each.
    }
    \label{fig:app_mock_proximity_sightlines}
\end{figure}

Figure~\ref{fig:app_mock_proximity_sightlines} shows the resulting
strongly non-periodic mock transmission field. The inner region
retains substantial flux and fluctuations, whereas the outer region
approaches a low-transmission level. The individual realizations vary
around this common smooth radial trend, reproducing the main windowing
challenge of the proximity-zone power-spectrum analysis.

Because the OQE is applied directly to $F$, without subtracting
$\mu(v)$, its relevant population moment is the uncentred second
moment rather than the covariance of $F-\mu$. For these mocks this
moment is known independently of the generated realizations:
\begin{equation}
    \mathbf M\equiv\langle\mathbf F\mathbf F^{\rm T}\rangle
    =\boldsymbol\mu\boldsymbol\mu^{\rm T}
    +\mathbf D_A\mathbf C_g\mathbf D_A,
    \qquad \mathbf D_A\equiv\mathrm{diag}(A_i).
    \label{eq:app_mock_second_moment}
\end{equation}
We use this exact population moment to determine the reference band
powers for the \emph{stationary, zero-mean covariance model} fitted by
the OQE, rather than identifying the original Lorentzian $P_g(k)$ as
the expected OQE result. With $p_\alpha$ denoting the fitted absolute
band powers, this model is
$\mathbf C(\mathbf p)=\sum_\alpha p_\alpha\mathbf Q_\alpha+
\mathbf N$, where
$Q_{\alpha,ij}=\pi^{-1}\int_{k_\alpha^-}^{k_\alpha^+}
\cos[k(v_i-v_j)]\,\mathrm{d}k$ and
$\mathbf N=(1000)^{-2}\mathbf I$ in the generator's normalized
flux units. The deterministic population target $\mathbf p_{\rm pop}$
is obtained by minimizing the expected Gaussian negative
log-likelihood,
\begin{equation}
    \mathbf p_{\rm pop}
    =\underset{\mathbf p>0}{\operatorname{arg\,min}}\;
    \frac12\left[
      \ln\det\mathbf C(\mathbf p)
      +\operatorname{Tr}\!\left(
      \mathbf C(\mathbf p)^{-1}\mathbf M\right)
    \right].
    \label{eq:app_mock_population_target}
\end{equation}
At an unconstrained stationary point this is equivalent to requiring
$\operatorname{Tr}[\mathbf C^{-1}\mathbf Q_\alpha
\mathbf C^{-1}(\mathbf M-\mathbf C)]=0$ for every fitted band.
The population calculation uses neither the generated flux
realizations nor their FFT or OQE measurements. Its nuisance,
science, and guard bands follow the construction in
section~\ref{sec:oqe}: one fitted low-$k$ nuisance band, 20 reported
science bands (three linear followed by 17 logarithmic), and three
high-$k$ guard bands, with a science cutoff at
$0.85\,k_{\rm Nyq}$. Importantly, $\mathbf p_{\rm pop}$ is the
pseudo-true stationary-model target for the specified non-stationary
flux ensemble, not the latent input spectrum and not an exact
finite-sample expectation of the adaptive, recursively smoothed OQE.

\begin{figure}[tbp]
    \centering
    \includegraphics[width=\textwidth]
    {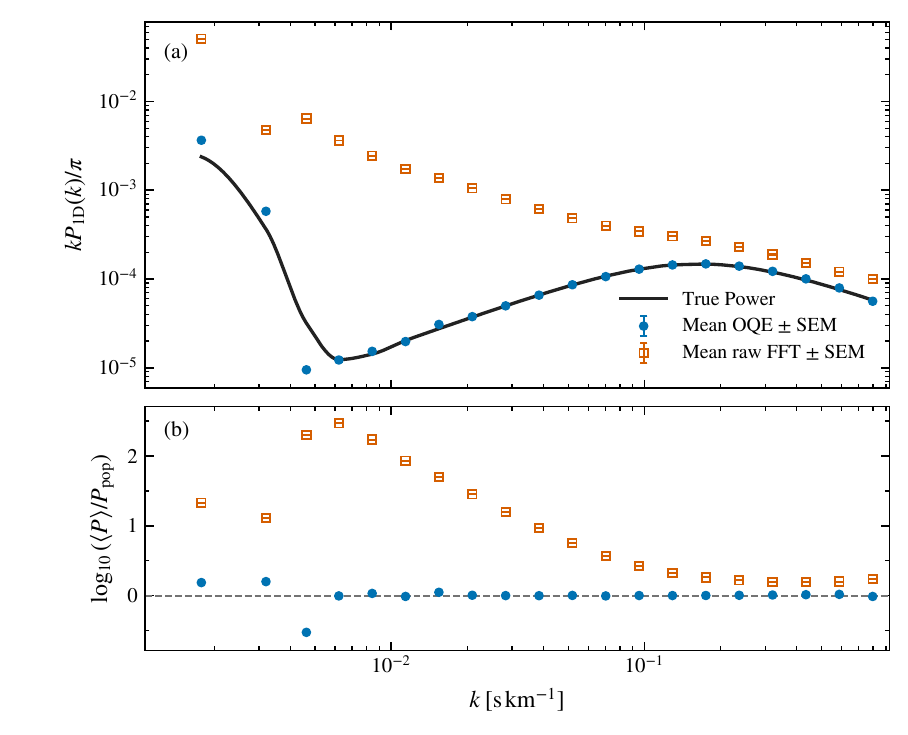}
    \caption{
        OQE recovery test on 30 independent datasets of 100 non-periodic mock sightlines each. Upper panel: $kP_F(k)/\pi$ for the independently computed stationary-model population target (black), mean recovered OQE (blue circles), and mean raw FFT (orange squares), with standard errors of the dataset means. Lower panel: $\log_{10}(\langle P\rangle/P_{\rm pop})$ for OQE and FFT; the dashed line marks agreement with the population target.
    }
    \label{fig:app_oqe_mock_validation}
\end{figure}

The validation results are shown in
figure~\ref{fig:app_oqe_mock_validation}. The ensemble-mean OQE
closely follows the independently determined population target over
most of the reported wavenumber range. The largest visible departures
occur among the first few low-$k$ bands, particularly close to the
narrow minimum in the reference spectrum at
$k\sim5\times10^{-3}\,\mathrm{s\,km^{-1}}$; at higher
wavenumbers the OQE-to-target ratio remains near unity. The raw FFT
measurements, by contrast, lie substantially above this population
OQE target at low and intermediate $k$, and the discrepancy decreases
towards higher wavenumbers. This comparison does not establish that a
raw FFT is biased with respect to its \emph{own} ensemble-mean
periodogram: the raw FFT and the stationary-covariance OQE target are
different statistical quantities for a field with a non-constant mean
and variance. It instead demonstrates why these estimators need not
agree when applied directly to finite, non-stationary proximity-zone
flux records.

The agreement between the recovered OQE band powers and the
independently constructed population target supports the numerical
implementation of the finite-interval estimator under a controlled,
proximity-zone-like non-stationary test. It does not by itself test
robustness to instrumental effects or prove an unbiased recovery of
the underlying latent Gaussian power spectrum; those are distinct
questions from recovery of the OQE's specified population target.

% -----------------------------------------------------------------------------
% APPENDIX D
% -----------------------------------------------------------------------------

\section{Comparison of OQE, DCT-II, and FFT estimators}
\label{sec:estimator_comparison}
\label{app:estimator_comparison}

We compare the transmitted-flux power recovered using the OQE
with estimates obtained from a direct discrete Fourier transform,
computed using a fast Fourier transform (FFT), and a type-II
discrete cosine transform (DCT-II). The purpose of this comparison
is to assess the sensitivity of the recovered scale dependence to
the choice of spectral estimator, rather than to provide an
independent validation of the OQE. Controlled validation tests
are presented in appendix~\ref{app:oqe_validation}.
All three estimators are applied to the same native transmitted-flux
field along the full 2048-pixel sightlines, without radial cropping
or the $20\,\text{\AA}$ smoothing used to define $R_{\rm p}$.
The FFT and DCT-II estimates are converted to the same $P_F(k)$
convention and compared over the science $k$-range of the OQE.

The distinction between these estimators is particularly relevant
for finite, non-periodic proximity-zone spectra. The discrete
Fourier transform implicitly assumes a periodic continuation
of the analysed sightline,
\begin{equation*}
    F_{\rm FFT}(v+mL_v)=F(v),
    \qquad m\in\mathbb{Z},
\end{equation*}
where $L_v$ is the velocity length of the sightline.
When $F(0)\neq F(L_v^-)$, this continuation introduces an
artificial endpoint discontinuity of magnitude
$\Delta F_{\rm FFT}=F(0)-F(L_v^-)$. The resulting spectral
leakage can redistribute power across wavenumbers
\cite{Harris1978}, affecting the recovered small-scale flux power.

The DCT-II mitigates this endpoint discontinuity by adopting
an even, half-sample-symmetric extension of the discrete data
\cite{Ahmed1974,Strang1999}. For sightline samples $F_n$,
with $n=0,\ldots,N-1$, the reflected continuation satisfies
\begin{equation*}
    F_{-1}=F_0,
    \qquad
    F_N=F_{N-1},
\end{equation*}
with the remaining samples reflected symmetrically outside
the original interval. In the continuum limit, this corresponds
to a Neumann-type boundary condition,
\begin{equation*}
    \left.
    \frac{{\rm d}F_{\rm DCT}}{{\rm d}v}
    \right|_{v=v_b}
    =0,
\end{equation*}
at the half-sample reflection boundaries $v_b$
\cite{Strang1999}. The DCT-II thus avoids the endpoint-value
mismatch associated with a direct FFT, making it a suitable
choice for initializing the OQE covariance. Nevertheless,
its imposed reflection symmetry can modify the recovered
power when the physical flux field has non-zero gradients
at the boundaries.

In contrast, the pixel-space OQE described in
section~\ref{sec:oqe} evaluates the likelihood directly over
the finite set of analysed pixels, accounting for finite-window
mode coupling through the covariance and band-power response
matrices without imposing a periodic or reflected continuation.
More sophisticated Fourier-space estimators can also account
for finite windows, masking, and non-uniform weighting
\cite{Ravoux2023,Lokken2025}. The FFT and DCT-II considered here
therefore serve as diagnostic comparisons rather than as an
assessment of the limitations of Fourier methods in general.

\begin{figure}[tbp]
    \centering
    \includegraphics[width=\textwidth]
    {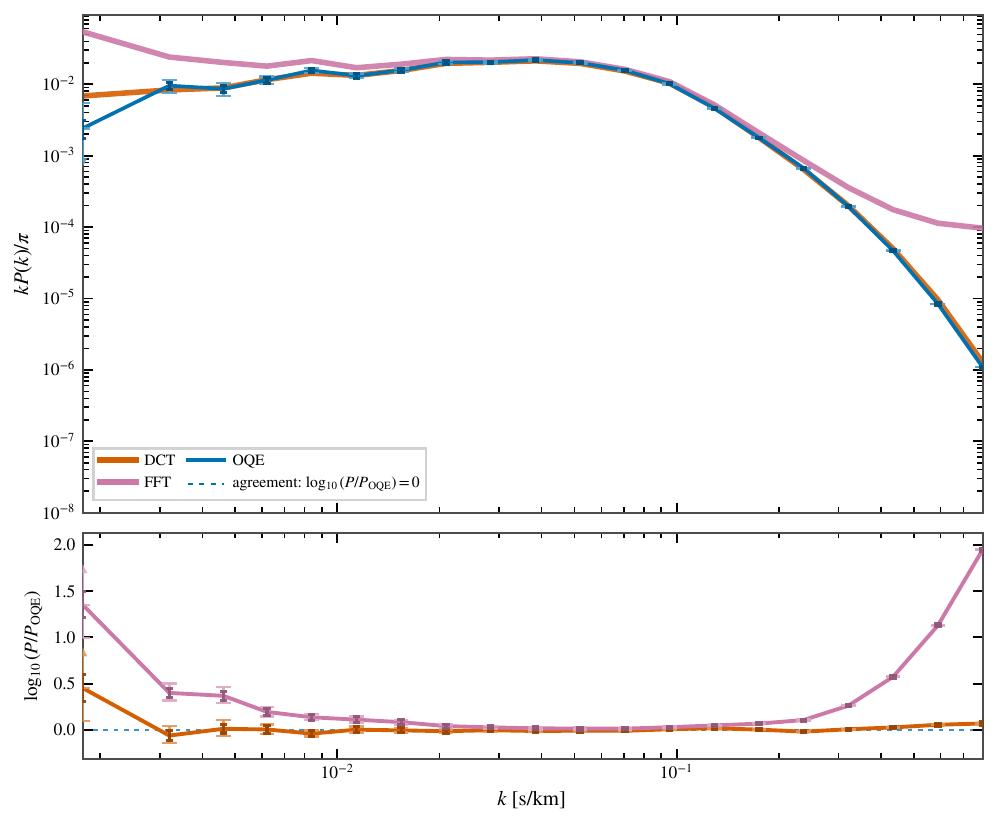}
    \caption{
        Comparison of OQE (blue), DCT-II (orange), and FFT
        (magenta) estimates from the same CDM proximity-zone
        sightlines at $t_{\rm q}=1\,{\rm Myr}$.
        The upper panel shows $kP_F(k)/\pi$; the corresponding
        lower panel shows the transform-estimator power relative
        to the OQE on a logarithmic scale.
        Only the estimation method is varied.
    }
    \label{fig:oqe_fft_dct_comparison}
\end{figure}

Figure~\ref{fig:oqe_fft_dct_comparison} compares the dimensionless
flux power, $kP_F(k)/\pi$, recovered using the three estimators
for CDM proximity-zone spectra at $t_{\rm q}=1\,{\rm Myr}$.
Since the same transmitted-flux samples are used in each case,
differences between the recovered spectra arise from the
choice of estimator.

% --------------------------------------------------------------------
% PARAGRAPH TO BE ADDED AFTER THE FINAL FIGURE IS INSPECTED:
%
% Quantitatively describe:
% (i) the range over which OQE, FFT, and DCT-II agree;
% (ii) where the largest estimator-dependent deviations occur;
% (iii) whether the relative behaviour changes systematically with
%       quasar lifetime.
%
% Do not discuss the CDM--WDM science interpretation here.
% --------------------------------------------------------------------

The comparison illustrates the sensitivity of the recovered
flux power to the treatment of finite, non-periodic sightlines.
We adopt the OQE as our fiducial estimator because it treats
the finite sightline directly in pixel space, accounts for
power outside the reported science range through the nuisance
bands described in section~\ref{sec:oqe}, and provides the
corresponding band-power covariance. Comparisons with the FFT
and DCT-II serve as consistency checks rather than establishing
the unbiasedness of the OQE. Controlled recovery tests are
presented in appendix~\ref{app:oqe_validation}.
%
% -----------------------------------------------------------------------------
% APPENDIX E
% -----------------------------------------------------------------------------

% -----------------------------------------------------------------------------
% APPENDIX E
% -----------------------------------------------------------------------------

\section{Dependence on the number of sightlines}
\label{app:number_of_quasars}

To examine the sensitivity of our results to the number of
available quasar sightlines, we repeat the fiducial CDM--WDM
comparison using subsets of 50 and 10 sightlines, in addition
to the original 100-sightline sample. We consider the
$m_{\rm WDM}=3\,\mathrm{keV}$ model at a fixed quasar lifetime
$t_{\rm q}=1\,\mathrm{Myr}$ and luminosity $M_{1450}=-27$.
The smaller samples are randomly selected from the original
top-100 halo sightlines, using the same sightline indices
in CDM and WDM to preserve the coordinate-matched comparison.
The radiative-transfer outputs and OQE configuration are
otherwise unchanged, allowing us to assess the effect of
sample size on the recovered flux power and its uncertainties.

\begin{figure}[tbp]
    \centering
    \includegraphics[width=\textwidth]
    {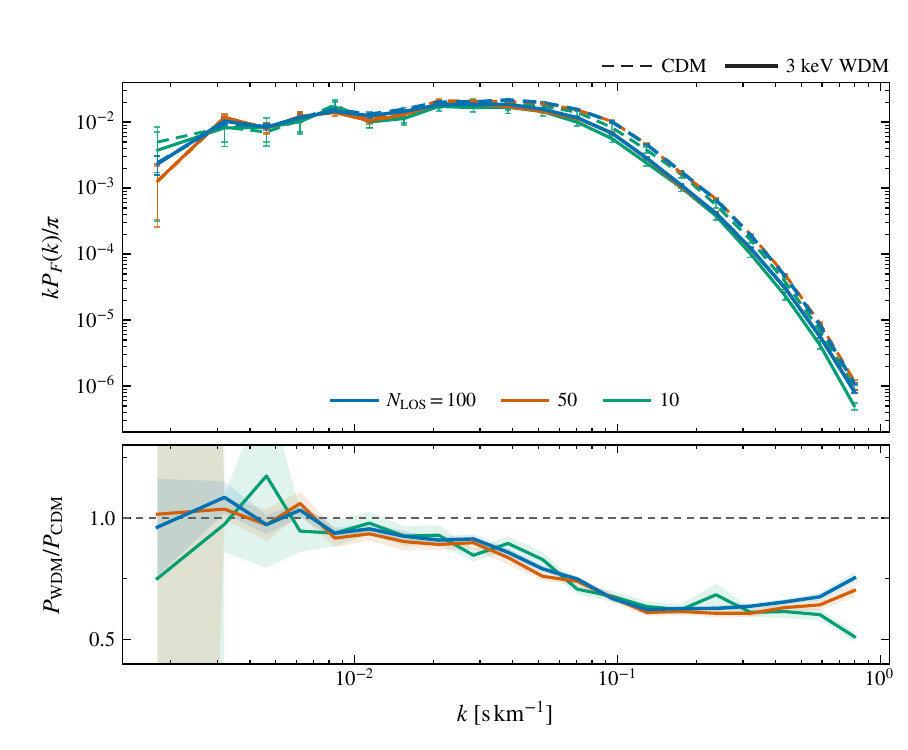}
    \caption{
        Sample-size dependence for CDM and $3\,\mathrm{keV}$ WDM at $t_{\rm q}=1\,\mathrm{Myr}$ and $M_{1450}=-27$. Upper panel: $kP_F(k)/\pi$ for 100 (blue), 50 (orange), and 10 (green) sightlines, with CDM dashed and WDM solid. Lower panel: the corresponding WDM/CDM power ratios. Upper-panel shading and whiskers indicate Fisher and bootstrap uncertainties, respectively; lower-panel shading shows ratio uncertainties. The subsets use matched CDM/WDM sightline indices.
    }
    \label{fig:sightline_number_comparison}
\end{figure}

Figure~\ref{fig:sightline_number_comparison} shows that the
overall shape of the transmitted-flux power spectrum remains
similar as the number of sightlines decreases. All three
samples exhibit a broad maximum near
$k\sim 2\times10^{-2}\,\mathrm{s\,km^{-1}}$, followed by
a steep decline towards higher wavenumbers. The spectra
obtained using 100 and 50 sightlines agree closely over
most of the measured range, while the 10-sightline sample
shows somewhat larger fluctuations in the recovered power,
particularly at low wavenumbers. As expected, reducing the
sample size also increases the estimated uncertainties,
most noticeably in the lowest-$k$ bands.

The lower panel demonstrates that the characteristic
CDM--WDM difference is broadly preserved across the three
sample sizes. The WDM-to-CDM ratios remain close to unity
on large scales and exhibit a similar decline below unity
at $k\gtrsim 3\times10^{-2}\,\mathrm{s\,km^{-1}}$.
At intermediate and high wavenumbers, the ratios for
the 100- and 50-sightline samples closely overlap,
approaching approximately $0.6$--$0.7$ over a substantial
part of the suppressed region. The 10-sightline sample
recovers the same overall trend, although its ratio
exhibits larger fluctuations, especially at the smallest
and largest measured wavenumbers.

These results indicate that the qualitative suppression
of WDM flux power relative to CDM is not strongly altered
by reducing the sample to 50 or even 10 sightlines in
this particular realization. However, the considerably
larger uncertainties for the smallest sample limit the
precision with which the suppression can be measured.
Moreover, the 50- and 10-sightline results represent
individual random subsets rather than averages over many
independently selected subsets. They therefore provide
a robustness check of the recovered spectral features,
rather than a complete characterization of sample-size
convergence or the number of observed quasars required
for a statistically significant WDM constraint.

% =============================================================================
% ACKNOWLEDGMENTS
% =============================================================================

% =============================================================================
% ACKNOWLEDGMENTS
% =============================================================================

\acknowledgments

AT acknowledges the Indian Institute of Technology
Kharagpur's Semester Away Project Program (SAPP),
through which this research was undertaken at the
Tata Institute of Fundamental Research (TIFR), Mumbai.
AT also thanks TIFR for hosting the research project
and providing institutional support. GK and SM acknowledge the support of the Department of Atomic Energy, Government of India, under Project Identification Numbers RTI-4012 and RTI-4013. MV is supported by INFN INDARK and SISSA IDEAS grants. MV is partially
supported by the Fondazione ICSC, Spoke 3 “Astrophysics
and Cosmos Observations”, Piano Nazionale di Ripresa e
Resilienza Project ID CN00000013 “Italian Research Center on High-Performance Computing, Big Data and Quantum
Computing” funded by MUR Missione 4 Componente 2 In-
vestimento 1.4: Potenziamento strutture di ricerca e creazione
di “campioni nazionali di R\&S (M4C2-19)” - Next Generation EU (NGEU). SS acknowledges financial support from the Spanish Ministry
of Science and Innovation through the PID2024-159420NB-C41
project and the ``Excelencia Severo Ochoa'' program
(CEX2024-001441-S from MICIU AEI
10.13039/\allowbreak 501100011033) and the European Union
through the ERC Consolidator Grant program (COSMO-LYA,
grant agreement 101044612). Views and opinions expressed
are however those of the authors only and do not
necessarily reflect those of the European Union or
the European Research Council Executive Agency. Neither
the European Union nor the granting authority can be held
responsible for them. IFAE is partially funded by the
CERCA program of the Generalitat de Catalunya. JSB acknowledges support by STFC consolidated grant ST/X000982/1. This work was performed partially using the DiRAC Data Intensive service CSD3 at the University of Cambridge, managed by the University of Cambridge University Information Services on behalf of the STFC DiRAC HPC Facility.

\medskip
\noindent\textbf{Declaration of generative AI use:}
OpenAI ChatGPT (GPT-6) was used to assist with the
development and debugging of code for numerical analysis
and figure generation, as well as manuscript drafting,
editing, and literature review. All AI-assisted code,
results, figures, and text were reviewed and validated
by the authors, who take full responsibility for the
accuracy, integrity, and conclusions of this work.

\section*{Data Availability Statement}

The cosmological hydrodynamical simulations used in this
work are part of the publicly available
{\sc Sherwood--Relics} simulation suite
\cite{Puchwein2023}. Information on accessing these
simulations is provided at
\url{https://www.nottingham.ac.uk/astronomy/sherwood-relics/}.
The derived data products, including the mock quasar
proximity-zone spectra and transmitted-flux power-spectrum
measurements, are available from the corresponding author
upon reasonable request.

% =============================================================================
% BIBLIOGRAPHY
% ===========================================================================

\bibliographystyle{JHEP}
\bibliography{references}

\end{document}